\pdfoutput=1
\documentclass[a4paper,conference,compsoc]{IEEEtran}
\usepackage[T1]{fontenc}
\usepackage{amsmath,amssymb}
\usepackage{graphicx,booktabs,array,tabularx,multicol,fancyvrb}
\usepackage[table]{xcolor}
\usepackage{microtype}
\usepackage{pict2e}
\definecolor{withoutSupervisor}{HTML}{006457}
\definecolor{withSupervisor}{HTML}{C03416}
\newcommand{\seriesKey}[1]{%
  \begingroup\setlength{\unitlength}{1pt}%
  \begin{picture}(6,6)%
  \ifnum#1=0
    \color{withoutSupervisor}\linethickness{1pt}\put(3,3){\circle{4.4}}%
  \else
    \color{withSupervisor}\put(.6,.6){\rule{4.8pt}{4.8pt}}%
  \fi
  \end{picture}\endgroup}
\definecolor{softGray}{gray}{0.955}
\definecolor{headGray}{gray}{0.92}
\usepackage[nocompress,noadjust]{cite}
\usepackage{url}
\usepackage[hidelinks,bookmarksnumbered]{hyperref}
\hypersetup{pdftitle={Performance Evaluation of VibeCodeHPC with a Supervisor LLM},
  pdfauthor={Takahiro Katagiri, Shun-Ichiro Hayashi, Daichi Mukunoki, Tetsuya Hoshino},
  pdfsubject={Revised January 1, 2027},
  pdfkeywords={Auto-tuning, multi-agent systems, OpenMP, numerical validation, independent evaluation}}
\input{glyphtounicode}
\renewcommand{\thetable}{\Roman{table}}

\makeatletter
\renewcommand{\section}{\@startsection{section}{1}{\z@}{9pt plus 1pt minus 1pt}%
  {6pt plus 1pt minus 1pt}{\normalfont\large\bfseries}}
\renewcommand{\subsection}{\@startsection{subsection}{2}{\z@}{7pt plus 1pt minus 1pt}%
  {4pt plus 1pt minus 1pt}{\normalfont\sublargesize\bfseries\raggedright\hyphenpenalty=10000\relax}}
\def\ps@revision{\def\@oddhead{\hfil\normalfont\small Revised January 1, 2027}%
  \let\@evenhead\@oddhead\let\@oddfoot\@empty\let\@evenfoot\@empty}
\newcommand{\wideabstract}{\@twocolumntrue}

\makeatother
\newcounter{partletter}

\newcommand{\topic}[1]{\par\addvspace{5pt}\noindent
  {\raggedright\bfseries #1\par}\nobreak\smallskip}
\newcommand{\subtopic}[1]{\par\addvspace{4pt}\noindent
  {\raggedright\itshape #1\par}\nobreak}

\newcommand{\listingtitle}[1]{\par\addvspace{5pt}\noindent
  {\small\bfseries #1\par}\nobreak}
\newcommand{\codesize}{\fontsize{8}{10.4}\selectfont}
\DefineVerbatimEnvironment{Code}{Verbatim}{fontsize=\codesize,
  xleftmargin=0pt,listparameters={\setlength{\topsep}{2pt}\setlength{\partopsep}{0pt}}}
\newcolumntype{L}{>{\raggedright\arraybackslash}X}
\newcolumntype{Y}[1]{>{\raggedright\arraybackslash}p{#1}}
\raggedcolumns
\begin{document}
\onecolumn
\pagestyle{plain}
\title{\LARGE Performance Evaluation of VibeCodeHPC\\with a Supervisor LLM}
\author{\IEEEauthorblockN{Takahiro Katagiri\textsuperscript{1}\qquad
  Shun-Ichiro Hayashi\textsuperscript{2}\qquad
  Daichi Mukunoki\textsuperscript{1}\qquad
  Tetsuya Hoshino\textsuperscript{1}}
\IEEEauthorblockA{\small\textsuperscript{1} Information Technology Center, Nagoya University\qquad
  \textsuperscript{2} Graduate School of Informatics, Nagoya University\\
  Nagoya, Aichi, Japan}}
\maketitle
\thispagestyle{plain}
\setlength{\columnsep}{16pt}
\setlength{\parskip}{1.2pt}
\begingroup\fontsize{9.4}{11}\selectfont

\noindent\textbf{\sffamily Abstract---}How large is the performance difference between auto-tuning trials with and without advice based on a prior search, and how long does it persist? VibeCodeHPC uses multiple large language models (LLMs) to optimize code. We added a supervisor LLM to propose search strategies. We first ran round 1 (R1) without the supervisor. The supervisor analyzed that record and advised the agents in a new trial starting from the same baseline. We evaluated three code generation configurations on Himeno, dense matrix multiplication (GEMM), and the NAS conjugate gradient benchmark (NAS-CG). For each benchmark and configuration, we ran three trials per condition. Each trial comprised four rounds with 30~minutes per round for candidate generation. After each round, we independently remeasured the accepted version on one CPU node. All 216 evaluations across 54 trials passed numerical validation and audit. In the final round (R4), median speedup over the baseline was higher with the supervisor for all nine combinations. In 22 of 27 matched pairs, the code ran faster with the supervisor in R4. The median R4 speedup ratio across pairs (with versus without the supervisor) was 1.14$\times$ for Himeno, 1.17$\times$ for GEMM, and 1.57$\times$ for NAS-CG. Of the 22 pairs favoring the supervisor in R1, 19 also favored it in R4 and 18 favored it in every round. The largest ratio, 27.35$\times$, occurred in R3 of NAS-CG, where the code ran on 150 threads with the supervisor and one thread without it.\par\smallskip
\par\endgroup\smallskip
\fontsize{9.08}{10.47}\selectfont
\begin{multicols}{2}
\begingroup\section{Introduction}\label{sec:6}\endgroup
 Large language models (LLMs) can revise the code they generate in light of execution results. In MapCoder~\cite{mapcoder}, for example, four agents share the tasks of recalling similar examples, planning a solution, generating code, and debugging. In high-performance computing (HPC), many implementations can produce the same result, yet their runtimes depend on the machine and input. The challenge is to find a fast implementation within the search budget.\par
Two key measures of the quality of generated parallel code are correctness and speedup over a sequential implementation. Nichols et~al. evaluated both on scientific and parallel computing tasks in ParEval~\cite{pareval}. Liu et~al. expanded the test inputs in EvalPlus to detect more errors in generated code~\cite{evalplus}. During iterative optimization, each change calls for a numerical check and a performance comparison against a common baseline.\par
 These checks also leave a record of which changes worked. We ask whether this record can guide a new search in VibeCodeHPC~\cite{vibecodehpc}, a system in which multiple agents collaborate to optimize code.\par
 Selecting an implementation and runtime settings for a given machine and input is the task of software auto-tuning (AT). For numerical software, FIBER~\cite{fiber} classified the stages at which parameters can be tuned. ABCLibScript~\cite{abclibscript} lets users specify what to tune through directives. Researchers have applied ppOpen-AT~\cite{ppopenat} to finite difference simulations. Katagiri and Takahashi~\cite{japanese-at} discussed AT languages and auto-tuning of the fast Fourier transform (FFT).\par
 An LLM can use measurements to suggest which parameter or code segment to change next. Interpreting the results requires knowing the measurement conditions and the variability across runs~\cite{benchmarking}. For example, in sparse matrix-vector multiplication, one can vary the thread count while holding row blocks fixed, then vary the block boundaries at a fixed thread count to distinguish the two effects.\par
In VibeCodeHPC, a project manager (PM) directs implementation and updates the search strategy as work progresses~\cite{vibecodehpc}. We divide the search into rounds. A supervisor LLM proposes a strategy before each round (Fig.~1). The PM then revises implementation plans as measurements arrive during that round.\par
 We compare two conditions. With the supervisor LLM, the agents receive advice before each round. Without it, they rely on their own search history. We hold candidate generation time and measurement rules constant and track which changes the agents adopt and whether early performance differences persist.\par
 The three benchmarks stress different aspects of performance. Himeno~\cite{himeno} updates a regular grid. The PolyBench~\cite{polybench} kernel performs dense matrix multiplication (GEMM)~\cite{dgemm}. The NAS conjugate gradient benchmark (NAS-CG)~\cite{nas-benchmarks} relies on sparse matrix operations.\par
We used gpt-6.2-sol, Qwen3.8-\allowbreak{}Flash-\allowbreak{}Next-\allowbreak{}FP8 (125B), and Qwen3.8-\allowbreak{}27B-\allowbreak{}FP8 for code generation. A trial pair consists of two trials matched by problem, code generation configuration, and trial number. We first run round 1 (R1) without the supervisor. The supervisor analyzes that record and advises the agents before they start R1 of the second trial from the same baseline.\par
\topic{Contributions}
\par\smallskip\noindent\textbf{1) Auto-tuning with a supervisor LLM.} The supervisor analyzes R1 of a prior trial to guide a new search from the outset. It proposes a strategy before each round, and the PM revises implementation plans during the round.\par
\par\smallskip\noindent\textbf{2) Performance gains across benchmarks and models.} Across all nine combinations of three benchmarks (Himeno, GEMM, and NAS-CG) and three generation configurations, median speedup in the final round (R4) was higher with the supervisor LLM.\par
\par\smallskip\noindent\textbf{3) Persistence of the early performance advantage.} Of the 27 trial pairs, 22 favored the supervisor LLM in R1. Of these 22, 19 also favored it in R4 and 18 favored it in all four rounds.\par
\topic{Organization}
Sections II and III describe VibeCodeHPC and the supervisor LLM, respectively. Section~IV evaluates performance, Section~V reviews related work, and Section~VI presents conclusions and future work. Appendices A--C give code and measurements.\par
\end{multicols}

\clearpage

\fontsize{9.05}{10.42}\selectfont
\par\smallskip\noindent\makebox[\linewidth]{\includegraphics[width=0.871\linewidth]{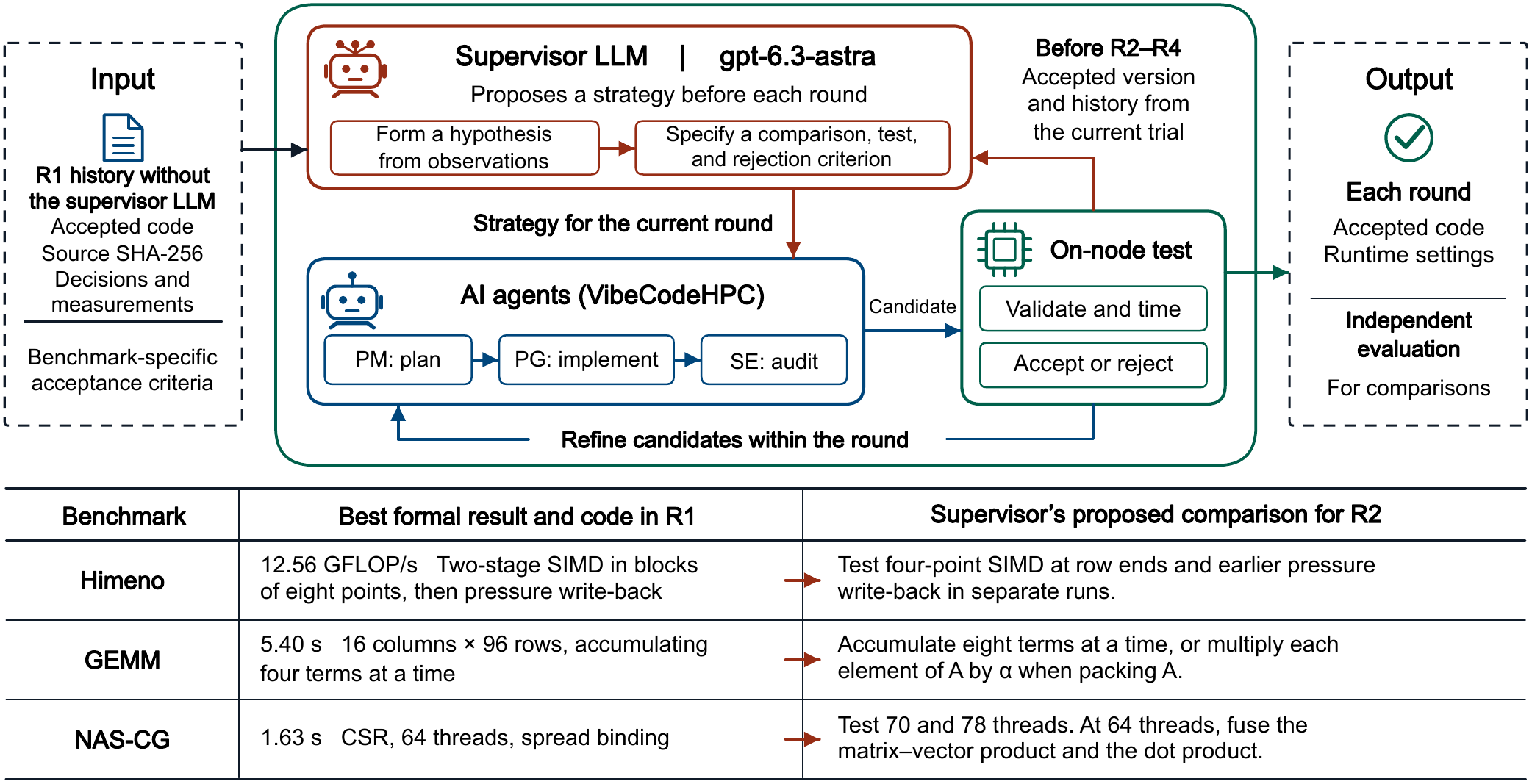}}\par
\refstepcounter{figure}\label{fig:1}\par\smallskip\noindent{\fontsize{8.3}{9.8}\selectfont Fig.~\thefigure. Search procedure in VibeCodeHPC with the supervisor LLM (gpt-6.3-astra, reasoning effort xhigh). Blue arrows show the cycle of candidate generation and testing within each round. Red arrows show how the search history informs the next strategy. For trial 1 with gpt-6.2-sol and the supervisor, the lower panel pairs each benchmark's best formal result in R1 with the comparison proposed for R2.\par}\smallskip
\begin{multicols}{2}
\begingroup\section{Overview of VibeCodeHPC}\label{sec:26}\endgroup
\begingroup\subsection{From User Requests to Optimization on the Target Machine}\label{sec:27}\endgroup
In VibeCodeHPC, developed by Hayashi et~al.~\cite{vibecodehpc}, users describe the computation and performance target in natural language. Multiple agents optimize the program on a supercomputer and use measurements from that machine to guide subsequent instructions and revisions.\par
 Fig.~2 shows the standard VibeCodeHPC workflow~\cite{vibe-workflow}. The user gives instructions and code to the PM and can monitor progress during execution. Programmers (PGs) refine the implementation using logs from the target machine, and a systems engineer (SE) summarizes the results. The PM advises the team and returns a report and the optimized code to the user.\par
\par\smallskip\noindent\makebox[\linewidth]{\includegraphics[width=0.78\linewidth]{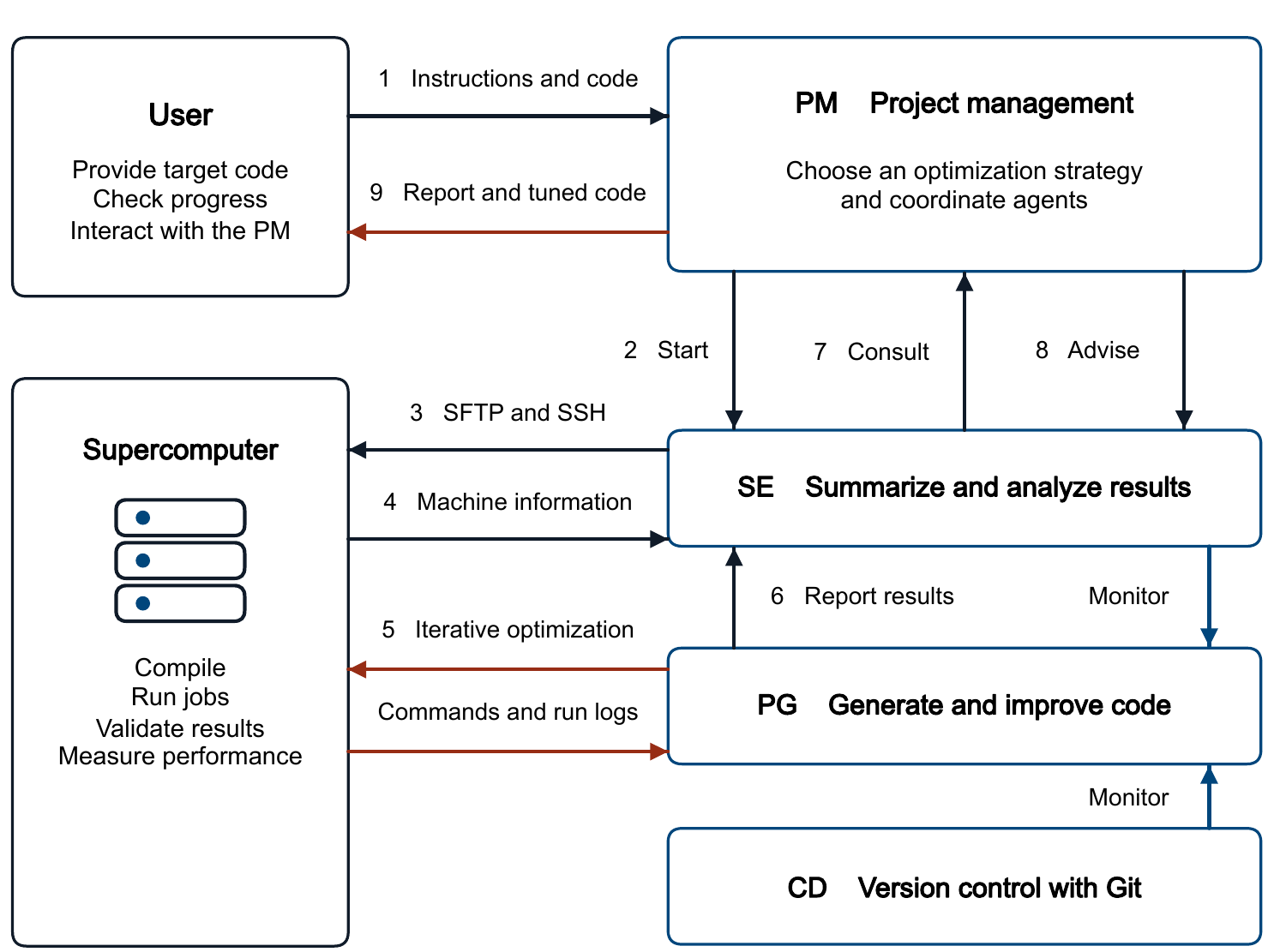}}\par
\refstepcounter{figure}\label{fig:2}\par\smallskip\noindent{\fontsize{8.3}{9.8}\selectfont Fig.~\thefigure. Standard VibeCodeHPC workflow, adapted from~\cite{vibe-workflow}. Numbers give the order of operations. Arrows show the flow of instructions, information, and deliverables.\par}\smallskip
\begingroup\subsection{Roles in the Original Study and Our Experiments}\label{sec:32}\endgroup
 Table~I compares our division of labor with that of Hayashi et~al.~\cite{vibecodehpc}. Hayashi et~al. used Claude Code and defined roles and reporting relationships in Markdown. Agents exchanged messages from separate tmux panes. The PM could adjust the number and expertise of agents to suit the task and computing environment.\par
\par\addvspace{4pt}\noindent\begin{minipage}{\linewidth}\centering\refstepcounter{table}\label{tab:1}\fontsize{8}{9.3}\selectfont TABLE \thetable\hspace{.58em}Roles in the Original Study and Our Experiments\par\vspace{2pt}
\fontsize{7.8}{9.1}\selectfont
\setlength{\tabcolsep}{1.6pt}\renewcommand{\arraystretch}{1.07}\begin{tabular}{>{\centering\arraybackslash}p{\dimexpr0.120\linewidth-2\tabcolsep\relax}>{\raggedright\arraybackslash}p{\dimexpr0.420\linewidth-2\tabcolsep\relax}>{\raggedright\arraybackslash}p{\dimexpr0.460\linewidth-2\tabcolsep\relax}}\toprule
\rowcolor{headGray}\textbf{Role} & \textbf{Original study~\cite{vibecodehpc}} & \textbf{This study} \\\midrule
PM & Interact with users, assign tasks, oversee work & Propose implementations throughout each round in both conditions \\
SE & Coordinate PGs, compile statistics and reports & Check code changes and computations by static analysis \\
PG & Adapt code to the target CPU or GPU and parallelization method & Two PGs generate candidates for the same problem \\
CD & Manage versions, documentation, and releases & Controller saves source and logs \\
\bottomrule\end{tabular}\par\end{minipage}\par\addvspace{4pt}
\par\smallskip\noindent{\fontsize{8.2}{9.8}\selectfont The continuous delivery (CD) agent manages releases. In our experiments, the controller archived the code and logs.\par}
\begingroup\subsection{Conditions Compared}\label{sec:36}\endgroup
 The SE reviewed each PG's candidate before submission. The experiment controller checked numerical correctness, timed the code, and decided whether to accept it. For example, when a PG changed the GEMM loop order or the number of columns updated together, the controller checked every output element against the reference.\par
 Both conditions used one PM, two PGs, and one SE. With the supervisor LLM, all four received the same advice before each round.\par
\begingroup\subsection{Roles of the PM and the Supervisor LLM}\label{sec:39}\endgroup
 Table~II compares the timing and scope of their proposals. The PM uses PG reports and the latest measurements to assign one new implementation idea to each PG. The PM can propose another candidate while earlier ones are still running.\par
 Before each round, the supervisor proposes a hypothesis and a test. For R1, it draws on the prior trial to suggest an implementation for each PG and an audit plan for the SE.\par
 In GEMM trial 1 with gpt-6.2-sol (Codex), for example, the supervisor suggested column parallelization to one PG and sequential blocking to the other. During R1, the PM added row partitioning and packing of matrix B.\par
 Separating the roles lets another model review the PM's strategy. Combining them lets the PM perform the analysis directly, eliminating the handoff (Section~IV-D).\par
\end{multicols}

\clearpage

\fontsize{9.22}{10.86}\selectfont
\par\addvspace{4pt}\noindent\begin{minipage}{\linewidth}\centering\refstepcounter{table}\label{tab:2}\fontsize{8}{9.3}\selectfont TABLE \thetable\hspace{.58em}Roles of the PM and the Supervisor LLM in Our Experiments\par\vspace{2pt}
\fontsize{8.3}{10}\selectfont
\setlength{\tabcolsep}{1.6pt}\renewcommand{\arraystretch}{1.12}\begin{tabular}{>{\raggedright\arraybackslash}p{\dimexpr0.150\linewidth-2\tabcolsep\relax}>{\raggedright\arraybackslash}p{\dimexpr0.410\linewidth-2\tabcolsep\relax}>{\raggedright\arraybackslash}p{\dimexpr0.440\linewidth-2\tabcolsep\relax}}\toprule
\rowcolor{headGray}\textbf{Aspect} & \textbf{Project manager (PM)} & \textbf{Supervisor LLM} \\\midrule
 Condition & Both with and without the supervisor LLM & Only with the supervisor LLM \\
Timing & Repeatedly within each 30-minute generation window & Once before each generation window \\
Inputs & Current trial's accepted version, PG reports, and latest measurements & R1 of the trial without the supervisor, then the search history and accepted version from the current trial \\
Proposal & One distinct implementation idea for each PG & A hypothesis about performance, a test, and a rejection criterion \\
Recipients & Each PG receives its own assignment & PM, both PGs, and SE receive the same advice \\
Model & Same generation model as the PGs (Codex or Qwen) & gpt-6.3-astra for all configurations, new session each round \\
Proposals per round & Median of 13 without the supervisor LLM\newline{}Median of 11 with the supervisor LLM & Once in each of the 108 rounds with the supervisor LLM \\
\bottomrule\end{tabular}\par\end{minipage}\par\addvspace{4pt}
\par\smallskip\noindent{\fontsize{8.2}{9.8}\selectfont For each of 108 rounds per condition, we counted each PM response with one idea per PG as a single proposal. We excluded proposals reused after a timeout and replies received after the deadline. The PGs wrote the code. The experiment controller decided which versions to accept.\par}
\begingroup\section{Introducing the Supervisor LLM}\label{sec:47}\endgroup
\begin{multicols}{2}
\begingroup\subsection{Advice for the First and Subsequent Rounds}\label{sec:49}\endgroup
 Each pair begins with a trial without the supervisor LLM. After R1, the supervisor compares the measurements of accepted and rejected candidates (Fig.~1, left). It uses that comparison to propose an implementation to try first and a way to test its hypothesis.\par
 The PM, PGs, and SE receive this advice before R1 of the second trial. That trial starts from the same baseline code and settings as the first. From R2 onward, the supervisor draws on the accepted version and search history of the second trial itself (Fig.~1, red arrows).\par
 Within each trial, the accepted version and search history carry over to the next round. At each round's end, we freeze the code and settings and remeasure performance independently. These measurements serve only to compare results (Fig.~1, right).\par
\begingroup\subsection{Inputs and Scope of Authority}\label{sec:53}\endgroup
 The experiment controller opens a new session for each recommendation. For the first, it supplies the baseline source and acceptance criteria, along with the prior trial's R1 measurements, excerpts from its search history, acceptance decisions, and the accepted source and its hash.\par
 The supervisor LLM formulates a hypothesis from the measurements, defines a test and a rejection criterion, and suggests a different implementation for each of the two PGs (PG1.1 and PG1.2). The PGs modify the code. The experiment controller submits jobs and makes acceptance decisions.\par
\end{multicols}
\begingroup\subsection{Procedure for a Pair of Trials}\label{sec:57}\endgroup
\begingroup\fontsize{8.0}{9.75}\selectfont\setlength{\tabcolsep}{2pt}\renewcommand{\arraystretch}{1.06}\noindent\begin{tabular}{p{\dimexpr\linewidth-4pt\relax}}\toprule
\rowcolor{softGray}01\hspace{5pt}Input  Problem B, generation configuration G, trial number i, rounds R = 4, candidate generation budget T = 1,800~s per round \\
02\hspace{5pt}For each condition in order (without the supervisor LLM, then with it), run lines 03--18 in a separate workspace \\
\rowcolor{softGray}03\hspace{14pt}Initialize code and settings from B, set the screening and formal records to their baseline values, and clear the history \\
04\hspace{14pt}If using the supervisor LLM \\
\rowcolor{softGray}05\hspace{23pt}Prior record $\leftarrow$ R1 search history and accepted source from the trial without the supervisor for the same (B, G, i) \\
06\hspace{23pt}Advice $\leftarrow$ Analyze the prior record, baseline, and acceptance criteria in a new session, excluding independent evaluations \\
\rowcolor{softGray}07\hspace{23pt}Verify the baseline code and records. Add only the initial advice to the new trial's history \\
08\hspace{14pt}For each round r = 1, \ldots{}, R \\
\rowcolor{softGray}09\hspace{23pt}If using the supervisor and r $>$ 1, update and log the advice using this trial's history and accepted version \\
10\hspace{23pt}If using the supervisor, give the advice to the PM, SE, and both PGs. Start the timer here in both conditions \\
\rowcolor{softGray}11\hspace{23pt}Until T expires, repeat the cycle of planning by the PM, implementation by the PGs, and review by the SE \\
12\hspace{32pt}On submitting an approved candidate, save both records, check numerical results, and measure screening performance \\
\rowcolor{softGray}13\hspace{32pt}If the candidate passes the checks and beats the screening record at submission, run the formal test \\
14\hspace{32pt}After validation and audit, replace the current screening record if the screening result is better \\
\rowcolor{softGray}15\hspace{32pt}Accept a validated, audited candidate if its formal result beats both records (at submission and decision). Update code, settings, and record \\
16\hspace{23pt}Stop generation and apply the same rules to pending results. Retain the accepted version and settings if no candidate improves the record \\
\rowcolor{softGray}17\hspace{23pt}Freeze the accepted version and settings, remeasure independently, and save the result for comparison only \\
18\hspace{23pt}If r = 1 and there is no supervisor, save the history and accepted version for the initial analysis. Exclude independent results \\
\rowcolor{softGray}19\hspace{5pt}Compare the two trials' independent evaluations round by round \\
\bottomrule\end{tabular}\par\endgroup
\refstepcounter{figure}\label{fig:3}\par\smallskip\noindent{\fontsize{8.3}{9.8}\selectfont Fig.~\thefigure. Search procedure for a trial pair. The supervisor analyzes R1 of the first trial before advising the agents in the second trial. The controller processes concurrent results in order of arrival.\par}\smallskip
\begin{multicols}{2}
Line 18 of Fig.~3 saves the first trial's R1 record. Lines 5--7 use that record to prepare the initial advice for the second trial. Line 9 updates the advice using only the second trial's history. The candidate generation budget starts after delivery of the advice.\par
 While one candidate is running, another may set a new formal record. The controller therefore compares each formal result with the records at submission and at decision time and accepts the candidate only if it beats both (lines 12--16).\par
\end{multicols}
\par\smallskip\noindent{\fontsize{8.2}{9.8}\selectfont The PM, PGs, and SE receive only the supervisor's recommendation from the prior trial. If a later analysis times out, the previous strategy remains in effect and is logged separately from new proposals. We received responses to all 27 initial and 81 subsequent requests.\par}

\clearpage

\fontsize{9.6}{11.6}\selectfont
\begin{multicols}{2}
\begingroup\subsection{Linking Strategies to Measurements}\label{sec:84}\endgroup
 The lower panel of Fig.~1 links the best formal results in R1 to the supervisor's proposals for R2 in Codex trial 1. For Himeno, the supervisor asked one PG to process the last four points of each row using single instruction, multiple data (SIMD) operations and the other to write back pressure earlier. For GEMM, it proposed two tests. One doubled the number of inner-product terms accumulated at a time from four to eight. The other applied the scalar coefficient while packing matrix A.\par
 For NAS-CG, the distinction between formal testing and independent evaluation matters from the first recommendation. In Codex trial 1 without the supervisor, R1 ended with a four-thread implementation using compressed sparse row (CSR) storage. The supervisor used its best formal time of 12.91~s in the initial analysis. The separate evaluation took 13.20~s.\par
 The supervisor LLM suggested that PG1.1 access the original CSR data directly and that PG1.2 replicate a frequently accessed vector in each memory domain. It recommended starting both tests with 32 threads and spread binding. In R1 with the supervisor LLM, the formal time fell to 2.38, 2.15, 1.81, 1.70, and 1.63~s as the thread count rose to 32, 40, 48, 56, and 64, respectively. The 48- and 56-thread versions used identical source code.\par
 Fig.~1 reports the 64-thread version's formal time of 1.63~s. Independent evaluation of that version took 1.62~s. For R2, the supervisor LLM proposed testing 70 and 78 threads and fusing the sparse matrix-vector product and dot product into one loop at 64 threads. The search ultimately selected 69 threads in R2 and retained that setting through R4.\par
\begingroup\section{Performance Evaluation}\label{sec:88}\endgroup
\begingroup\subsection{Experimental Design and Models}\label{sec:89}\endgroup
\topic{Benchmark Selection}
The Himeno benchmark~\cite{himeno} isolates the Jacobi iteration used to solve the pressure Poisson equation in fluid dynamics. Its stencil accesses a regular neighborhood on a three-dimensional grid. Traversal order and the timing of write-back therefore affect memory access. When SIMD operations update several grid points at once, the order in which squared residuals are summed also affects performance.\par
LAPACK uses dense matrix multiplication (GEMM)~\cite{dgemm} to update the trailing submatrix in blocked LU factorization~\cite{dgetrf}. Updating several rows or columns together allows reuse of elements in registers and cache.\par
NAS-CG estimates an eigenvalue of a sparse matrix by inverse iteration, solving a linear system by the conjugate gradient method at each step~\cite{nas-benchmarks}. Sparse matrix-vector multiplication accesses vector elements indirectly by column index. Partitioning rows by nonzero count can balance the work across threads.\par
 Thus, the main tuning decisions concern grid traversal in Himeno, data reuse in GEMM, and load balancing across threads in NAS-CG. We used a common trial procedure with validation rules specific to each problem.\par
\topic{Trial Design and the 30-Minute Candidate Generation Budget}
For each problem, we ran three trials per condition for each of three generation configurations, giving 18 trials. Pairing trials 1--3 across conditions gave nine pairs per problem and 27 in total. Both trials in every pair ran for four rounds (Fig.~3).\par
 In each round, the PM, two PGs, and SE shared 30~minutes (1,800~s) for candidate generation (Fig.~3). This included inference, retries, compilation, job submission, waiting for CPUs, execution, and analysis. At the deadline, we stopped generating candidates and waited for submitted jobs to finish. We timed advice and independent evaluation separately. Each condition received 54~hours for candidate generation (27 trials $\times$ 4 rounds $\times$ 30~minutes).\par
\topic{Generation Models and Supervisor LLM}
\par\addvspace{4pt}\noindent\begin{minipage}{\linewidth}\centering\refstepcounter{table}\label{tab:3}\fontsize{8}{9.3}\selectfont TABLE \thetable\hspace{.58em}Models and Inference Settings\par\vspace{2pt}
\fontsize{7.5}{9.7}\selectfont
\setlength{\tabcolsep}{1.6pt}\renewcommand{\arraystretch}{1.12}\begin{tabular}{>{\centering\arraybackslash}p{\dimexpr0.140\linewidth-2\tabcolsep\relax}>{\raggedright\arraybackslash}p{\dimexpr0.430\linewidth-2\tabcolsep\relax}>{\centering\arraybackslash}p{\dimexpr0.150\linewidth-2\tabcolsep\relax}>{\raggedright\arraybackslash}p{\dimexpr0.280\linewidth-2\tabcolsep\relax}}\toprule
\rowcolor{headGray}\textbf{Role} & \textbf{Requested model ID} & \textbf{Effort} & \textbf{Inference} \\\midrule
Code & gpt-6.2-sol & xhigh & Codex CLI \\
Code & Qwen3.8-\allowbreak{}Flash-\allowbreak{}Next-\allowbreak{}FP8 & xhigh & 4 GPUs (TP 4) \\
Code & Qwen3.8-\allowbreak{}27B-\allowbreak{}FP8 & xhigh & 1 GPU (TP 1) \\
Advice & gpt-6.3-astra & xhigh & New session \\
\bottomrule\end{tabular}\par\end{minipage}\par\addvspace{4pt}
Table~III lists the requested model IDs and reasoning effort. On Flow2 Type II at Nagoya University's Information Technology Center, Qwen3.8-\allowbreak{}Flash-\allowbreak{}Next-\allowbreak{}FP8 (125B) ran on four GPUs and Qwen3.8-\allowbreak{}27B-\allowbreak{}FP8 on one. TP denotes the degree of tensor parallelism. For Qwen, the 30-minute clock started once the model was loaded and ready for inference. Both models used thinking mode, temperature 1.00, top\_p 0.95, and a 65,536-token output limit.\par
 We refer to the three generation configurations in Table~III as Codex, Qwen 4 GPU, and Qwen 1 GPU, respectively. Model names follow the requested identifiers. Preparing 27 initial and 81 subsequent recommendations took 7,930.86~s in total, or 73.43~s per recommendation. We verified delivery by matching the advice to all 432 agent inputs (four recipients in each of 108 rounds).\par
\topic{Measurement Environment}
We measured performance on one Flow2 Type I node with two AMD EPYC 9965 processors and 384 physical cores in total. We compiled candidates with GNU C or GNU Fortran 11.5.0. The default flags were -O3 -fopenmp -ffp-contract=off -fno-fast-math. We set {\small\ttfamily OMP\_\allowbreak{}DYNAMIC=\allowbreak{}FALSE}, {\small\ttfamily OMP\_\allowbreak{}PLACES=\allowbreak{}cores}, and {\small\ttfamily OMP\_\allowbreak{}WAIT\_\allowbreak{}POLICY=\allowbreak{}PASSIVE}.\par
For Himeno and GEMM, we set {\small\ttfamily OMP\_\allowbreak{}NUM\_\allowbreak{}THREADS=\allowbreak{}384} and {\small\ttfamily OMP\_\allowbreak{}PROC\_\allowbreak{}BIND=\allowbreak{}spread}. The 384 threads apply to parallel regions. Sequential code runs on one thread. For NAS-CG, we specified the thread count and binding policy for each candidate.\par
\end{multicols}

\clearpage

\fontsize{9.38}{11.1}\selectfont
\begin{multicols}{2}
\begingroup\subsection{Candidate Acceptance and Evaluation}\label{sec:106}\endgroup
\topic{Screening, Formal Acceptance, and Independent Evaluation}
We held inputs, problem size, and workload constant across candidates and specified which code could change for each problem. Before acceptance, we checked numerical validation results and matched the SHA-256 hashes of the measured and accepted source files (Table~IV). For NAS-CG, we compared the files before inserting thread-count instrumentation.\par
\par\addvspace{4pt}\noindent\begin{minipage}{\linewidth}\centering\refstepcounter{table}\label{tab:4}\fontsize{8}{9.3}\selectfont TABLE \thetable\hspace{.58em}Rules for Screening, Acceptance, and Independent Evaluation\par\vspace{2pt}
\fontsize{8}{9.6}\selectfont
\setlength{\tabcolsep}{1.6pt}\renewcommand{\arraystretch}{1.1}\begin{tabular}{>{\raggedright\arraybackslash}p{\dimexpr0.210\linewidth-2\tabcolsep\relax}>{\raggedright\arraybackslash}p{\dimexpr0.790\linewidth-2\tabcolsep\relax}}\toprule
\rowcolor{headGray}\textbf{Stage} & \textbf{Decision rule and use of results} \\\midrule
Screening & Test a candidate formally if it passes the checks and beats the screening record at submission. \\
Formal acceptance & Accept a candidate only if it passes validation and audit and beats the formal record at both submission and decision time. \\
Independent evaluation & Rerun the accepted version at the end of each round solely for performance comparison. \\
\bottomrule\end{tabular}\par\end{minipage}\par\addvspace{4pt}
If no candidate improved the formal record, we kept the accepted version and settings. For GEMM and NAS-CG, we timed each stage once if the first run took at least 10~s. Otherwise, we used the shortest of three runs. Independent evaluation included unchanged versions. We checked numerical results, exit status, timings, raw logs, and source code.\par
\topic{Speedup and Summary Statistics}
Table~V defines speedup S. For Himeno, we divided measured performance P by baseline performance $P_0$. For GEMM and NAS-CG, we divided baseline time $t_0$ by measured time t. A speedup of 1$\times$ denotes baseline performance. Higher values indicate faster code.\par
\par\addvspace{4pt}\noindent\begin{minipage}{\linewidth}\centering\refstepcounter{table}\label{tab:5}\fontsize{8}{9.3}\selectfont TABLE \thetable\hspace{.58em}Baselines and Speedup by Benchmark\par\vspace{2pt}
\fontsize{8}{9.6}\selectfont
\setlength{\tabcolsep}{1.6pt}\renewcommand{\arraystretch}{1.1}\begin{tabular}{>{\centering\arraybackslash}p{\dimexpr0.180\linewidth-2\tabcolsep\relax}>{\centering\arraybackslash}p{\dimexpr0.310\linewidth-2\tabcolsep\relax}>{\centering\arraybackslash}p{\dimexpr0.310\linewidth-2\tabcolsep\relax}>{\centering\arraybackslash}p{\dimexpr0.200\linewidth-2\tabcolsep\relax}}\toprule
\rowcolor{headGray}\textbf{Problem} & \textbf{Screening} & \textbf{Formal test} & \textbf{Speedup} \\\midrule
Himeno & 4.49~GFLOP/s & 4.27~GFLOP/s & P / $P_0$ \\
GEMM & 39.69~s & 39.69~s & $t_0$ / t \\
NAS-CG & 4.59~s & 49.45~s & $t_0$ / t \\
\bottomrule\end{tabular}\par\end{minipage}\par\addvspace{4pt}
\par\smallskip\noindent{\fontsize{8.2}{9.8}\selectfont We computed all ratios from unrounded measurements.\par}
For a given problem, configuration, and round, we compare speedups in two ways. For the ratio of medians, we first take the median speedup over the three trials in each condition, then divide the median with the supervisor LLM by the median without it. For the median paired ratio, we first divide the two speedups within each matched pair in that same order, then take the median of the resulting ratios. Values above 1$\times$ favor the supervisor.\par
 To measure progress within one condition, we similarly distinguish the ratio of the R4 and R1 medians from the median of the R4/R1 ratios for individual trials.\par
 For each pair of consecutive rounds, we divided the later speedup by the earlier one. For each problem and condition, we identified the largest gain across 27 intervals (3 configurations $\times$ 3 trials $\times$ 3 intervals). We calculated gains over the formal record separately for each candidate.\par
\topic{1) Acceptance Criteria for Himeno and GEMM}
\subtopic{Himeno --- Single-Precision Jacobi Iteration~\cite{himeno}}
Only the C function jacobi could change. We tested four grids (7$\times$9$\times$11, 18$\times$13$\times$34, 32$\times$32$\times$64, and 128$\times$128$\times$256) with standard and random initial values (seed 20261103). For each grid and initialization, we tested four cases. Three used a single call with one, two, or five iterations. The fourth used consecutive calls with one and two iterations. In all 32 cases, we checked the pressure field, residual, preservation of inputs, boundary values, and guard regions outside the arrays.\par
 The tolerance for each element was the absolute tolerance plus the relative tolerance times the magnitude of the reference value. The absolute and relative tolerances were $10^{-6}$ and 2$\times10^{-5}$ for pressure and $10^{-7}$ and $\gamma$ + 2$\times10^{-5}$ for the residual. Here $\gamma = Nu/(1-Nu)$, N is the number of interior points, and u = $2^{-24}$ is the single-precision unit roundoff.\par
For size M (128$\times$128$\times$256), we timed jacobi with a monotonic clock after three warm-up iterations. Each iteration performs 34 operations at each of 125$\times$125$\times$253 points~\cite{himeno}. We chose n for a target runtime of one second. Of three short runs, we retained those lasting 0.50--2.00~s and used the highest valid throughput (GFLOP/s). With t the shortest valid time in seconds, we set the formal iteration count to $\lceil 66n/t \rceil$. Formal testing and independent evaluation each used one run of at least 60~s. Short runs in independent evaluation served only to set the iteration count.\par
\subtopic{GEMM --- Double-Precision Dense Matrix Multiplication}
The GEMM kernel in PolyBench/Fortran 1.0~\cite{polybench} computes the DGEMM operation $C\leftarrow \alpha AB +\beta C$~\cite{dgemm}. Each matrix is 4000$\times$4000, with $\alpha$ = 32412 and $\beta$ = 2123. Arrays c(j,i), a(k,i), and b(j,k) store $C_{ij}$, $A_{ik}$, and $B_{kj}$, respectively. Here and in Appendix~B, row and column directions refer to the first (j) and second (i) subscripts of the Fortran array c, respectively. We required the relative Frobenius error $\lVert C-C_{\rm ref}\rVert_F/\lVert C_{\rm ref}\rVert_F$ over all 16 million entries to be at most $10^{-12}$. The accepted versions computed the DGEMM operation directly in these loops.\par
 We applied this tolerance in every GEMM trial. We used the supplied PolyBench timer for the entire kernel, excluding initialization and validation. Shorter times indicate better performance. Of 72 independent evaluations, nine used one run and 63 used the minimum of three.\par
We compiled the Himeno and GEMM baselines with -O3 and without OpenMP. Speedups thus also reflect differences in compiler settings. Counting 2$\times4000^3$ operations for GEMM gives a throughput of $128/t$ GFLOP/s.\par
\topic{2) Acceptance Criteria for NAS-CG}
\subtopic{Inputs, Permitted Changes, and Execution Conditions}
We ran the double-precision OpenMP conjugate gradient (CG) benchmark from NAS Parallel Benchmarks (NPB) 3.4.4. Class C has dimension 150,000, NONZER = 15, a shift of 110, and 75 outer iterations~\cite{nas-sizes}. In matrix generation, we inserted a barrier immediately after each prefix sum for rowstr and nzloc. We timed this common baseline on one thread and restricted tuning to conj\_grad.\par
 R1 and R2 used CSR. We tuned the thread count (1--384), binding (spread or close), row partitioning, and first-touch memory placement. From R3 onward, trials starting a round with a parallel CSR version could change the storage format but had to retain the thread count, binding, and predefined nonuniform memory access (NUMA) policy. Actual page placement depends on the runtime environment. Trials still using sequential code continued to explore parallelization.\par
\end{multicols}

\clearpage

\fontsize{9.8}{12}\selectfont
\begin{multicols}{2}
\subtopic{Shortened Screening and Formal Acceptance}
Screening used seven outer iterations of Class C with 25 inner iterations each. We compared x, the approximate solution z, the residual, and the eigenvalue estimate $\zeta$ with reference values for the shortened run. Candidates passing this stage underwent validation on Classes S and C (Table~VI).\par
\par\addvspace{4pt}\noindent\begin{minipage}{\linewidth}\centering\refstepcounter{table}\label{tab:6}\fontsize{8}{9.3}\selectfont TABLE \thetable\hspace{.58em}Numerical Validation and Thread Placement Checks for NAS-CG\par\vspace{2pt}
\fontsize{8.4}{10.2}\selectfont
\setlength{\tabcolsep}{1.6pt}\renewcommand{\arraystretch}{1.14}\begin{tabular}{>{\raggedright\arraybackslash}p{\dimexpr0.260\linewidth-2\tabcolsep\relax}>{\raggedright\arraybackslash}p{\dimexpr0.740\linewidth-2\tabcolsep\relax}}\toprule
\rowcolor{headGray}\textbf{Item} & \textbf{Acceptance criterion} \\\midrule
Official $\zeta$ & Relative error against reference at most $10^{-10}$. \\
x, z, residual & Absolute tolerance $10^{-10}$, relative tolerance $10^{-8}$. Nonnegative residual. \\
Matrix and iterations & Matrix SHA-256 matches the reference before and after execution. Each outer iteration has 25 inner iterations. \\
Placement & Team size matches the request. Threads bind to distinct physical cores. \\
\bottomrule\end{tabular}\par\end{minipage}\par\addvspace{4pt}
\subtopic{Independent Evaluation}
For both formal testing and independent evaluation, we ran all 75 Class C outer iterations with 25 inner iterations each. We allowed one format conversion during warm-up and timed all work within each iteration~\cite[p.~21]{nas-benchmarks}. We used the accepted thread count and binding and the official timer (0.01~s resolution). Of 72 independent evaluations, 30 used one run and 42 used the minimum of three.\par
 We used the shortened baseline time of 4.59~s for screening. To calculate speedup, we divided the full single-thread baseline time of 49.45~s by the measured time for all 75 outer iterations.\par
\begingroup\subsection{Experimental Results}\label{sec:138}\endgroup
\topic{Final-Round Comparison}
All 54 trials reached R4. All 216 independent evaluations (72 per problem) passed numerical validation and audit (Appendices A--C). Of 2,819 candidates submitted for evaluation, 515 reached formal testing and 356 improved the formal record. More than one candidate could set a record in a single round. The 356 updates occurred in 127 of the 216 rounds. In every one of those 127 rounds, the final source code differed from the code at the start. Of the remaining 89 rounds, 55 had submissions but no improvement and 34 had no submissions.\par
 Table~VII summarizes R4. Across all nine combinations of benchmark and generation configuration, median speedup was higher with the supervisor LLM. The code was faster with the supervisor in 22 of 27 pairs. The median paired ratio was 1.17$\times$ across all 27 pairs. Calculated separately for the nine pairs per benchmark, it was 1.14$\times$ for Himeno, 1.17$\times$ for GEMM, and 1.57$\times$ for NAS-CG.\par
\end{multicols}
\medskip
\par\addvspace{4pt}\noindent\begin{minipage}{\linewidth}\centering\refstepcounter{table}\label{tab:7}\fontsize{8}{9.3}\selectfont TABLE \thetable\hspace{.58em}R4 Speedup over the Baseline (Minimum / Median / Maximum) and Performance Ratios. The Last Column Gives the Fraction of Pairs in Which the Code Ran Faster with the Supervisor LLM.\par\vspace{2pt}
\fontsize{8.5}{10.6}\selectfont
\setlength{\tabcolsep}{1.6pt}\renewcommand{\arraystretch}{1.27}\begin{tabular}{>{\centering\arraybackslash}p{\dimexpr0.100\linewidth-2\tabcolsep\relax}>{\centering\arraybackslash}p{\dimexpr0.140\linewidth-2\tabcolsep\relax}>{\centering\arraybackslash}p{\dimexpr0.200\linewidth-2\tabcolsep\relax}>{\centering\arraybackslash}p{\dimexpr0.200\linewidth-2\tabcolsep\relax}>{\centering\arraybackslash}p{\dimexpr0.120\linewidth-2\tabcolsep\relax}>{\centering\arraybackslash}p{\dimexpr0.140\linewidth-2\tabcolsep\relax}>{\centering\arraybackslash}p{\dimexpr0.100\linewidth-2\tabcolsep\relax}}\toprule
\rowcolor{headGray}\textbf{Problem} & \textbf{Configuration} & \textbf{Without supervisor LLM ($\times$)} & \textbf{With supervisor LLM ($\times$)} & \textbf{Ratio of medians} & \textbf{Median paired ratio} & \textbf{Pairs favoring supervisor} \\\midrule
 Himeno & Codex & 3.24 / 3.71 / 3.71 & 2.67 / 4.28 / 4.65 & 1.15 & 1.15 & 2/3 \\
\rowcolor{softGray}Himeno & Qwen 4 GPU & 1.06 / 1.07 / 2.81 & 1.17 / 1.21 / 2.63 & 1.13 & 1.09 & 2/3 \\
Himeno & Qwen 1 GPU & 1.01 / 1.02 / 1.06 & 1.19 / 2.20 / 2.33 & 2.15 & 2.18 & 3/3 \\
\rowcolor{softGray}GEMM & Codex & 6.84 / 7.16 / 7.47 & 7.59 / 7.95 / 7.96 & 1.11 & 1.11 & 3/3 \\
GEMM & Qwen 4 GPU & 2.80 / 4.37 / 4.93 & 5.91 / 6.15 / 7.33 & 1.41 & 1.49 & 3/3 \\
\rowcolor{softGray}GEMM & Qwen 1 GPU & 4.04 / 4.86 / 5.30 & 4.02 / 5.70 / 6.26 & 1.17 & 1.17 & 2/3 \\
NAS-CG & Codex & 6.97 / 23.00 / 41.55 & 30.34 / 31.30 / 36.09 & 1.36 & 1.32 & 2/3 \\
\rowcolor{softGray}NAS-CG & Qwen 4 GPU & 1.05 / 4.52 / 19.24 & 12.98 / 27.17 / 30.15 & 6.02 & 6.02 & 3/3 \\
NAS-CG & Qwen 1 GPU & 1.00 / 1.01 / 2.71 & 0.97 / 1.02 / 23.11 & 1.01 & 1.03 & 2/3 \\
\bottomrule\end{tabular}\par\end{minipage}\par\addvspace{4pt}
\vspace{9pt}
\begin{multicols}{2}
\topic{Performance by Round}
When did the differences observed in R4 first appear? We followed the same 27 pairs from R1 through R4. The code was faster with the supervisor LLM in 88 of 108 comparisons. Of 36 comparisons per benchmark, 32 favored the supervisor for Himeno and 28 each for GEMM and NAS-CG.\par
 Figures 4--6 summarize the same trials by configuration and condition. For each round, the solid line shows the highest speedup across three trials, and the error bar extends down to the lowest. Open circles mark the medians without the supervisor LLM. Filled squares mark the medians with it. We offset the two series horizontally for clarity.\par
\end{multicols}
R1 shows performance after one round of search from the common baseline. Different trials can yield the maximum in successive rounds. We therefore examine both the summary statistics in Tables~VIII--XVI and the individual measurements in Appendices A--C.\par

\clearpage

\fontsize{9.5}{11.4}\selectfont
\topic{1) Himeno Speedup by Round}
\par\noindent\makebox[\linewidth]{\small\bfseries Speedup ($\times$)\qquad\quad\seriesKey{0}~~Without the supervisor LLM\qquad\quad\seriesKey{1}~~With the supervisor LLM}\par\smallskip
\noindent\begin{minipage}{.327\linewidth}\centering\includegraphics[width=\linewidth]{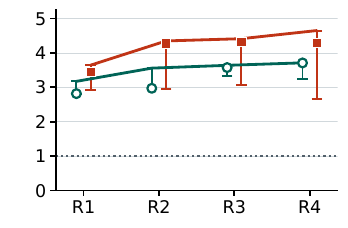}\par{\small\bfseries (a) Codex}\end{minipage}\hfill\begin{minipage}{.327\linewidth}\centering\includegraphics[width=\linewidth]{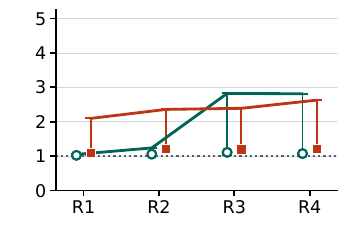}\par{\small\bfseries (b) Qwen 4 GPU}\end{minipage}\hfill\begin{minipage}{.327\linewidth}\centering\includegraphics[width=\linewidth]{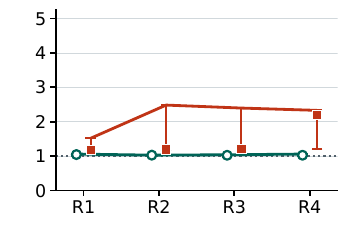}\par{\small\bfseries (c) Qwen 1 GPU}\end{minipage}\par
\refstepcounter{figure}\label{fig:4}\par\smallskip\noindent{\fontsize{8.3}{9.8}\selectfont Fig.~\thefigure. Himeno speedup relative to the formal baseline of 4.27~GFLOP/s. Solid lines connect the highest speedups across rounds. In each round, the marker shows the median of three trials and the error bar extends down to the minimum. The dotted line marks 1$\times$.\par}\smallskip
\par\addvspace{4pt}\noindent\begin{minipage}{\linewidth}\centering\refstepcounter{table}\label{tab:8}\fontsize{8}{9.3}\selectfont TABLE \thetable\hspace{.58em}Himeno Speedup by Round (Codex, $\times$)\par\vspace{2pt}
\fontsize{8.5}{10}\selectfont
\setlength{\tabcolsep}{1.6pt}\renewcommand{\arraystretch}{1.28}\begin{tabular}{>{\centering\arraybackslash}p{\dimexpr0.250\linewidth-2\tabcolsep\relax}>{\centering\arraybackslash}p{\dimexpr0.150\linewidth-2\tabcolsep\relax}>{\centering\arraybackslash}p{\dimexpr0.150\linewidth-2\tabcolsep\relax}>{\centering\arraybackslash}p{\dimexpr0.150\linewidth-2\tabcolsep\relax}>{\centering\arraybackslash}p{\dimexpr0.150\linewidth-2\tabcolsep\relax}>{\centering\arraybackslash}p{\dimexpr0.150\linewidth-2\tabcolsep\relax}}\toprule
\rowcolor{headGray}\textbf{Condition} & \textbf{Statistic} & \textbf{R1} & \textbf{R2} & \textbf{R3} & \textbf{R4} \\\midrule
 Without supervisor LLM & Minimum & 2.81 & 2.94 & 3.34 & 3.24 \\
\rowcolor{softGray}Without supervisor LLM & Median & 2.82 & 2.97 & 3.57 & 3.71 \\
Without supervisor LLM & Maximum & 3.17 & 3.56 & 3.64 & 3.71 \\
With supervisor LLM & Minimum & 2.93 & 2.97 & 3.07 & 2.67 \\
\rowcolor{softGray}With supervisor LLM & Median & 3.45 & 4.28 & 4.32 & 4.28 \\
With supervisor LLM & Maximum & 3.65 & 4.35 & 4.42 & 4.65 \\
\bottomrule\end{tabular}\par\end{minipage}\par\addvspace{4pt}
\par\addvspace{4pt}\noindent\begin{minipage}{\linewidth}\centering\refstepcounter{table}\label{tab:9}\fontsize{8}{9.3}\selectfont TABLE \thetable\hspace{.58em}Himeno Speedup by Round (Qwen 4 GPU, $\times$)\par\vspace{2pt}
\fontsize{8.5}{10}\selectfont
\setlength{\tabcolsep}{1.6pt}\renewcommand{\arraystretch}{1.28}\begin{tabular}{>{\centering\arraybackslash}p{\dimexpr0.250\linewidth-2\tabcolsep\relax}>{\centering\arraybackslash}p{\dimexpr0.150\linewidth-2\tabcolsep\relax}>{\centering\arraybackslash}p{\dimexpr0.150\linewidth-2\tabcolsep\relax}>{\centering\arraybackslash}p{\dimexpr0.150\linewidth-2\tabcolsep\relax}>{\centering\arraybackslash}p{\dimexpr0.150\linewidth-2\tabcolsep\relax}>{\centering\arraybackslash}p{\dimexpr0.150\linewidth-2\tabcolsep\relax}}\toprule
\rowcolor{headGray}\textbf{Condition} & \textbf{Statistic} & \textbf{R1} & \textbf{R2} & \textbf{R3} & \textbf{R4} \\\midrule
 Without supervisor LLM & Minimum & 1.02 & 1.02 & 1.03 & 1.06 \\
\rowcolor{softGray}Without supervisor LLM & Median & 1.02 & 1.05 & 1.11 & 1.07 \\
Without supervisor LLM & Maximum & 1.05 & 1.24 & 2.82 & 2.81 \\
With supervisor LLM & Minimum & 1.03 & 1.14 & 1.18 & 1.17 \\
\rowcolor{softGray}With supervisor LLM & Median & 1.09 & 1.20 & 1.19 & 1.21 \\
With supervisor LLM & Maximum & 2.10 & 2.36 & 2.39 & 2.63 \\
\bottomrule\end{tabular}\par\end{minipage}\par\addvspace{4pt}
\par\addvspace{4pt}\noindent\begin{minipage}{\linewidth}\centering\refstepcounter{table}\label{tab:10}\fontsize{8}{9.3}\selectfont TABLE \thetable\hspace{.58em}Himeno Speedup by Round (Qwen 1 GPU, $\times$)\par\vspace{2pt}
\fontsize{8.5}{10}\selectfont
\setlength{\tabcolsep}{1.6pt}\renewcommand{\arraystretch}{1.28}\begin{tabular}{>{\centering\arraybackslash}p{\dimexpr0.250\linewidth-2\tabcolsep\relax}>{\centering\arraybackslash}p{\dimexpr0.150\linewidth-2\tabcolsep\relax}>{\centering\arraybackslash}p{\dimexpr0.150\linewidth-2\tabcolsep\relax}>{\centering\arraybackslash}p{\dimexpr0.150\linewidth-2\tabcolsep\relax}>{\centering\arraybackslash}p{\dimexpr0.150\linewidth-2\tabcolsep\relax}>{\centering\arraybackslash}p{\dimexpr0.150\linewidth-2\tabcolsep\relax}}\toprule
\rowcolor{headGray}\textbf{Condition} & \textbf{Statistic} & \textbf{R1} & \textbf{R2} & \textbf{R3} & \textbf{R4} \\\midrule
 Without supervisor LLM & Minimum & 1.02 & 1.01 & 0.98 & 1.01 \\
\rowcolor{softGray}Without supervisor LLM & Median & 1.04 & 1.03 & 1.02 & 1.02 \\
Without supervisor LLM & Maximum & 1.06 & 1.03 & 1.04 & 1.06 \\
With supervisor LLM & Minimum & 1.05 & 1.17 & 1.20 & 1.19 \\
\rowcolor{softGray}With supervisor LLM & Median & 1.17 & 1.19 & 1.21 & 2.20 \\
With supervisor LLM & Maximum & 1.52 & 2.48 & 2.40 & 2.33 \\
\bottomrule\end{tabular}\par\end{minipage}\par\addvspace{4pt}
\vspace{9pt}
\begin{multicols}{2}
\subtopic{(a) Codex}
Fig.~4(a) and Table~VIII show that R4 speedup with the supervisor LLM ranged from 2.67$\times$ to 4.65$\times$, with a median of 4.28$\times$. In trial 1, the version without the supervisor became faster in R3. In R4 it achieved 13.84~GFLOP/s, compared with 11.40~GFLOP/s for the version with the supervisor.\par
\subtopic{(b) Qwen 4 GPU}
In Fig.~4(b) and Table~IX, the supervisor LLM was associated with a higher median but a lower maximum speedup in R4. Trial 3 yielded both R4 maxima. Its paired ratio fell from 2.00$\times$ in R1 to 0.85$\times$ in R3. Appendix~A.1 describes the implementation change without the supervisor LLM.\par
\subtopic{(c) Qwen 1 GPU}
Fig.~4(c) and Table~X show that with the supervisor LLM, the maximum speedup fell from 2.40$\times$ in R3 to 2.33$\times$ in R4 while the median rose from 1.21$\times$ to 2.20$\times$. In trial 3, which gave the median in both rounds, throughput rose from 5.16 to 9.38~GFLOP/s when the code grouped temporary variables for four points into arrays. In trial 1, the version accepted in R2 remained in use through R4, when it achieved 9.94~GFLOP/s.\par
\end{multicols}
\par\smallskip\noindent{\fontsize{8.2}{9.8}\selectfont Tables~XXIII and XXIV give independent evaluations for each trial. The code was faster with the supervisor LLM in all nine pairs in R1 and R2 and in seven pairs in each of R3 and R4.\par}

\clearpage

\fontsize{9.5}{11.4}\selectfont
\topic{2) GEMM Speedup by Round}
\par\noindent\makebox[\linewidth]{\small\bfseries Speedup ($\times$)\qquad\quad\seriesKey{0}~~Without the supervisor LLM\qquad\quad\seriesKey{1}~~With the supervisor LLM}\par\smallskip
\noindent\begin{minipage}{.327\linewidth}\centering\includegraphics[width=\linewidth]{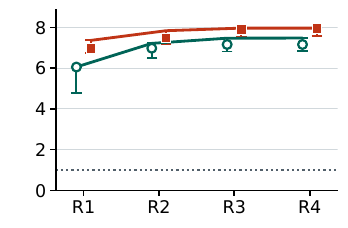}\par{\small\bfseries (a) Codex}\end{minipage}\hfill\begin{minipage}{.327\linewidth}\centering\includegraphics[width=\linewidth]{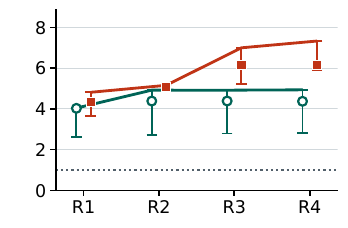}\par{\small\bfseries (b) Qwen 4 GPU}\end{minipage}\hfill\begin{minipage}{.327\linewidth}\centering\includegraphics[width=\linewidth]{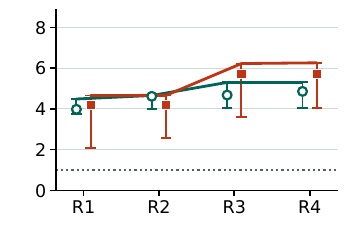}\par{\small\bfseries (c) Qwen 1 GPU}\end{minipage}\par
\smallskip\noindent\makebox[\linewidth]{\includegraphics[width=.90\linewidth]{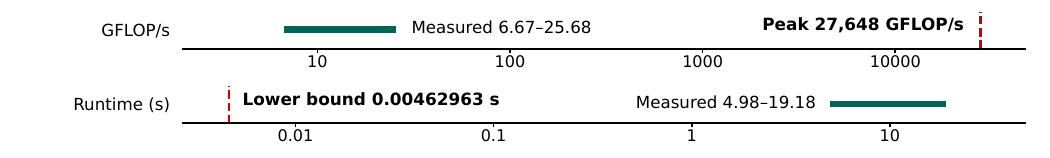}}\par
\refstepcounter{figure}\label{fig:5}\par\smallskip\noindent{\fontsize{8.3}{9.8}\selectfont Fig.~\thefigure. GEMM speedup relative to 39.69~s for the original code. In the upper panels, solid lines connect the maxima across rounds. Markers show the median of three trials and error bars extend down to the minimum. The dotted line marks 1$\times$. The lower panel compares the 72 independent evaluations with peak throughput and minimum runtime on log scales.\par}\smallskip
\par\addvspace{4pt}\noindent\begin{minipage}{\linewidth}\centering\refstepcounter{table}\label{tab:11}\fontsize{8}{9.3}\selectfont TABLE \thetable\hspace{.58em}GEMM Speedup by Round (Codex, $\times$)\par\vspace{2pt}
\fontsize{8.5}{10}\selectfont
\setlength{\tabcolsep}{1.6pt}\renewcommand{\arraystretch}{1.04}\begin{tabular}{>{\centering\arraybackslash}p{\dimexpr0.250\linewidth-2\tabcolsep\relax}>{\centering\arraybackslash}p{\dimexpr0.150\linewidth-2\tabcolsep\relax}>{\centering\arraybackslash}p{\dimexpr0.150\linewidth-2\tabcolsep\relax}>{\centering\arraybackslash}p{\dimexpr0.150\linewidth-2\tabcolsep\relax}>{\centering\arraybackslash}p{\dimexpr0.150\linewidth-2\tabcolsep\relax}>{\centering\arraybackslash}p{\dimexpr0.150\linewidth-2\tabcolsep\relax}}\toprule
\rowcolor{headGray}\textbf{Condition} & \textbf{Statistic} & \textbf{R1} & \textbf{R2} & \textbf{R3} & \textbf{R4} \\\midrule
 Without supervisor LLM & Minimum & 4.80 & 6.49 & 6.81 & 6.84 \\
\rowcolor{softGray}Without supervisor LLM & Median & 6.05 & 6.98 & 7.16 & 7.16 \\
Without supervisor LLM & Maximum & 6.06 & 7.21 & 7.47 & 7.47 \\
With supervisor LLM & Minimum & 6.73 & 7.21 & 7.52 & 7.59 \\
\rowcolor{softGray}With supervisor LLM & Median & 6.96 & 7.49 & 7.89 & 7.95 \\
With supervisor LLM & Maximum & 7.36 & 7.84 & 7.96 & 7.96 \\
\bottomrule\end{tabular}\par\end{minipage}\par\addvspace{4pt}
\par\addvspace{4pt}\noindent\begin{minipage}{\linewidth}\centering\refstepcounter{table}\label{tab:12}\fontsize{8}{9.3}\selectfont TABLE \thetable\hspace{.58em}GEMM Speedup by Round (Qwen 4 GPU, $\times$)\par\vspace{2pt}
\fontsize{8.5}{10}\selectfont
\setlength{\tabcolsep}{1.6pt}\renewcommand{\arraystretch}{1.04}\begin{tabular}{>{\centering\arraybackslash}p{\dimexpr0.250\linewidth-2\tabcolsep\relax}>{\centering\arraybackslash}p{\dimexpr0.150\linewidth-2\tabcolsep\relax}>{\centering\arraybackslash}p{\dimexpr0.150\linewidth-2\tabcolsep\relax}>{\centering\arraybackslash}p{\dimexpr0.150\linewidth-2\tabcolsep\relax}>{\centering\arraybackslash}p{\dimexpr0.150\linewidth-2\tabcolsep\relax}>{\centering\arraybackslash}p{\dimexpr0.150\linewidth-2\tabcolsep\relax}}\toprule
\rowcolor{headGray}\textbf{Condition} & \textbf{Statistic} & \textbf{R1} & \textbf{R2} & \textbf{R3} & \textbf{R4} \\\midrule
 Without supervisor LLM & Minimum & 2.63 & 2.74 & 2.79 & 2.80 \\
\rowcolor{softGray}Without supervisor LLM & Median & 4.03 & 4.38 & 4.39 & 4.37 \\
Without supervisor LLM & Maximum & 4.04 & 4.92 & 4.92 & 4.93 \\
With supervisor LLM & Minimum & 3.66 & 4.86 & 5.24 & 5.91 \\
\rowcolor{softGray}With supervisor LLM & Median & 4.33 & 5.08 & 6.15 & 6.15 \\
With supervisor LLM & Maximum & 4.81 & 5.16 & 7.00 & 7.33 \\
\bottomrule\end{tabular}\par\end{minipage}\par\addvspace{4pt}
\par\addvspace{4pt}\noindent\begin{minipage}{\linewidth}\centering\refstepcounter{table}\label{tab:13}\fontsize{8}{9.3}\selectfont TABLE \thetable\hspace{.58em}GEMM Speedup by Round (Qwen 1 GPU, $\times$)\par\vspace{2pt}
\fontsize{8.5}{10}\selectfont
\setlength{\tabcolsep}{1.6pt}\renewcommand{\arraystretch}{1.04}\begin{tabular}{>{\centering\arraybackslash}p{\dimexpr0.250\linewidth-2\tabcolsep\relax}>{\centering\arraybackslash}p{\dimexpr0.150\linewidth-2\tabcolsep\relax}>{\centering\arraybackslash}p{\dimexpr0.150\linewidth-2\tabcolsep\relax}>{\centering\arraybackslash}p{\dimexpr0.150\linewidth-2\tabcolsep\relax}>{\centering\arraybackslash}p{\dimexpr0.150\linewidth-2\tabcolsep\relax}>{\centering\arraybackslash}p{\dimexpr0.150\linewidth-2\tabcolsep\relax}}\toprule
\rowcolor{headGray}\textbf{Condition} & \textbf{Statistic} & \textbf{R1} & \textbf{R2} & \textbf{R3} & \textbf{R4} \\\midrule
 Without supervisor LLM & Minimum & 3.77 & 3.98 & 4.04 & 4.04 \\
\rowcolor{softGray}Without supervisor LLM & Median & 3.98 & 4.62 & 4.68 & 4.86 \\
Without supervisor LLM & Maximum & 4.48 & 4.66 & 5.30 & 5.30 \\
With supervisor LLM & Minimum & 2.07 & 2.57 & 3.59 & 4.02 \\
\rowcolor{softGray}With supervisor LLM & Median & 4.20 & 4.20 & 5.72 & 5.70 \\
With supervisor LLM & Maximum & 4.66 & 4.66 & 6.22 & 6.26 \\
\bottomrule\end{tabular}\par\end{minipage}\par\addvspace{4pt}
\vspace{9pt}
\begin{multicols}{2}
\subtopic{(a) Codex}
Median speedup was higher with the supervisor LLM in every round (Fig.~5(a), Table~XI). All 12 paired comparisons also favored the supervisor. Median R4 runtime was 5.54~s without the supervisor and 5.00~s with it, corresponding to 23.09 and 25.62~GFLOP/s, respectively.\par
\subtopic{(b) Qwen 4 GPU}
The gap in median speedup widened in R3 (Fig.~5(b), Table~XII). In R3 and R4, the lowest speedup with the supervisor LLM exceeded the highest without it, so all three pairs favored the supervisor. In R3 of trial 3, runtimes of 14.22~s without the supervisor and 6.46~s with it gave a paired ratio of 2.20$\times$.\par
\subtopic{(c) Qwen 1 GPU}
Median R4 speedup was higher with the supervisor LLM (Fig.~5(c), Table~XIII). In trial 2, however, the code was faster without the supervisor in all four rounds. With the supervisor, runtime fell from 19.18~s in R1 to 9.87~s in R4, close to the 9.82~s without it.\par
\end{multicols}
\par\smallskip\noindent{\fontsize{8.2}{9.8}\selectfont The lower panel of Fig.~5 shows the theoretical FP64 peak for 384 cores and the minimum time for $2MNK$ operations at that peak. Tables~XXVII and XXVIII give the measurements.\par}

\clearpage

\fontsize{9.5}{11.4}\selectfont
\topic{3) NAS-CG Speedup by Round}
\par\noindent\makebox[\linewidth]{\small\bfseries Speedup ($\times$)\qquad\quad\seriesKey{0}~~Without the supervisor LLM\qquad\quad\seriesKey{1}~~With the supervisor LLM}\par\smallskip
\noindent\begin{minipage}{.327\linewidth}\centering\includegraphics[width=\linewidth]{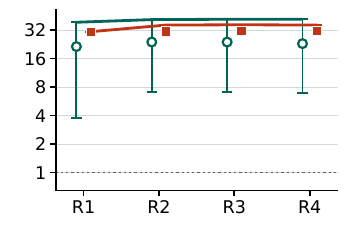}\par{\small\bfseries (a) Codex}\end{minipage}\hfill\begin{minipage}{.327\linewidth}\centering\includegraphics[width=\linewidth]{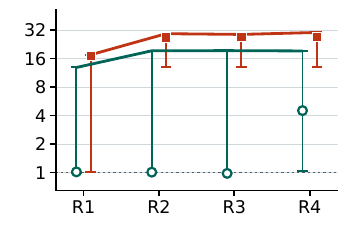}\par{\small\bfseries (b) Qwen 4 GPU}\end{minipage}\hfill\begin{minipage}{.327\linewidth}\centering\includegraphics[width=\linewidth]{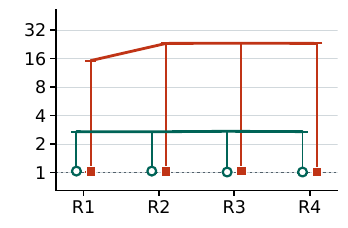}\par{\small\bfseries (c) Qwen 1 GPU}\end{minipage}\par
\refstepcounter{figure}\label{fig:6}\par\smallskip\noindent{\fontsize{8.3}{9.8}\selectfont Fig.~\thefigure. NAS-CG speedup relative to the single-thread baseline of 49.45~s. The vertical axis is logarithmic. Solid lines connect the highest speedups across rounds. In each round, the marker shows the median of three trials and the error bar extends down to the minimum. The dotted line marks 1$\times$.\par}\smallskip
\par\addvspace{4pt}\noindent\begin{minipage}{\linewidth}\centering\refstepcounter{table}\label{tab:14}\fontsize{8}{9.3}\selectfont TABLE \thetable\hspace{.58em}NAS-CG Speedup by Round (Codex, $\times$)\par\vspace{2pt}
\fontsize{8.5}{10}\selectfont
\setlength{\tabcolsep}{1.6pt}\renewcommand{\arraystretch}{1.28}\begin{tabular}{>{\centering\arraybackslash}p{\dimexpr0.250\linewidth-2\tabcolsep\relax}>{\centering\arraybackslash}p{\dimexpr0.150\linewidth-2\tabcolsep\relax}>{\centering\arraybackslash}p{\dimexpr0.150\linewidth-2\tabcolsep\relax}>{\centering\arraybackslash}p{\dimexpr0.150\linewidth-2\tabcolsep\relax}>{\centering\arraybackslash}p{\dimexpr0.150\linewidth-2\tabcolsep\relax}>{\centering\arraybackslash}p{\dimexpr0.150\linewidth-2\tabcolsep\relax}}\toprule
\rowcolor{headGray}\textbf{Condition} & \textbf{Statistic} & \textbf{R1} & \textbf{R2} & \textbf{R3} & \textbf{R4} \\\midrule
 Without supervisor LLM & Minimum & 3.75 & 7.16 & 7.10 & 6.97 \\
\rowcolor{softGray}Without supervisor LLM & Median & 21.41 & 23.89 & 23.89 & 23.00 \\
Without supervisor LLM & Maximum & 38.63 & 41.21 & 41.55 & 41.55 \\
With supervisor LLM & Minimum & 30.15 & 30.34 & 30.34 & 30.34 \\
\rowcolor{softGray}With supervisor LLM & Median & 30.52 & 30.91 & 31.30 & 31.30 \\
With supervisor LLM & Maximum & 30.71 & 36.09 & 36.36 & 36.09 \\
\bottomrule\end{tabular}\par\end{minipage}\par\addvspace{4pt}
\par\addvspace{4pt}\noindent\begin{minipage}{\linewidth}\centering\refstepcounter{table}\label{tab:15}\fontsize{8}{9.3}\selectfont TABLE \thetable\hspace{.58em}NAS-CG Speedup by Round (Qwen 4 GPU, $\times$)\par\vspace{2pt}
\fontsize{8.5}{10}\selectfont
\setlength{\tabcolsep}{1.6pt}\renewcommand{\arraystretch}{1.28}\begin{tabular}{>{\centering\arraybackslash}p{\dimexpr0.250\linewidth-2\tabcolsep\relax}>{\centering\arraybackslash}p{\dimexpr0.150\linewidth-2\tabcolsep\relax}>{\centering\arraybackslash}p{\dimexpr0.150\linewidth-2\tabcolsep\relax}>{\centering\arraybackslash}p{\dimexpr0.150\linewidth-2\tabcolsep\relax}>{\centering\arraybackslash}p{\dimexpr0.150\linewidth-2\tabcolsep\relax}>{\centering\arraybackslash}p{\dimexpr0.150\linewidth-2\tabcolsep\relax}}\toprule
\rowcolor{headGray}\textbf{Condition} & \textbf{Statistic} & \textbf{R1} & \textbf{R2} & \textbf{R3} & \textbf{R4} \\\midrule
 Without supervisor LLM & Minimum & 1.00 & 0.99 & 0.98 & 1.05 \\
\rowcolor{softGray}Without supervisor LLM & Median & 1.02 & 1.01 & 0.98 & 4.52 \\
Without supervisor LLM & Maximum & 12.88 & 19.32 & 19.39 & 19.24 \\
With supervisor LLM & Minimum & 1.02 & 12.91 & 12.95 & 12.98 \\
\rowcolor{softGray}With supervisor LLM & Median & 17.05 & 26.73 & 26.88 & 27.17 \\
With supervisor LLM & Maximum & 17.54 & 29.26 & 28.75 & 30.15 \\
\bottomrule\end{tabular}\par\end{minipage}\par\addvspace{4pt}
\par\addvspace{4pt}\noindent\begin{minipage}{\linewidth}\centering\refstepcounter{table}\label{tab:16}\fontsize{8}{9.3}\selectfont TABLE \thetable\hspace{.58em}NAS-CG Speedup by Round (Qwen 1 GPU, $\times$)\par\vspace{2pt}
\fontsize{8.5}{10}\selectfont
\setlength{\tabcolsep}{1.6pt}\renewcommand{\arraystretch}{1.28}\begin{tabular}{>{\centering\arraybackslash}p{\dimexpr0.250\linewidth-2\tabcolsep\relax}>{\centering\arraybackslash}p{\dimexpr0.150\linewidth-2\tabcolsep\relax}>{\centering\arraybackslash}p{\dimexpr0.150\linewidth-2\tabcolsep\relax}>{\centering\arraybackslash}p{\dimexpr0.150\linewidth-2\tabcolsep\relax}>{\centering\arraybackslash}p{\dimexpr0.150\linewidth-2\tabcolsep\relax}>{\centering\arraybackslash}p{\dimexpr0.150\linewidth-2\tabcolsep\relax}}\toprule
\rowcolor{headGray}\textbf{Condition} & \textbf{Statistic} & \textbf{R1} & \textbf{R2} & \textbf{R3} & \textbf{R4} \\\midrule
 Without supervisor LLM & Minimum & 1.01 & 1.00 & 1.01 & 1.00 \\
\rowcolor{softGray}Without supervisor LLM & Median & 1.04 & 1.04 & 1.01 & 1.01 \\
Without supervisor LLM & Maximum & 2.71 & 2.70 & 2.73 & 2.71 \\
With supervisor LLM & Minimum & 1.02 & 1.02 & 1.00 & 0.97 \\
\rowcolor{softGray}With supervisor LLM & Median & 1.03 & 1.03 & 1.04 & 1.02 \\
With supervisor LLM & Maximum & 15.22 & 23.11 & 23.22 & 23.11 \\
\bottomrule\end{tabular}\par\end{minipage}\par\addvspace{4pt}
\vspace{9pt}
\begin{multicols}{2}
\subtopic{(a) Codex}
In R4, median speedup was higher with the supervisor LLM, but the maximum was higher without it (Fig.~6(a), Table~XIV). The maximum came from trial 1 with the supervisor and trial 2 without it. Trial 1 used eight threads without the supervisor LLM and 69 with it. In trial 2, both versions used 96 threads with spread binding. The code ran in 1.19~s without the supervisor and 1.58~s with it.\par
\subtopic{(b) Qwen 4 GPU}
From R3 to R4, the maximum speedup without the supervisor LLM barely changed, but the median rose from 0.98$\times$ to 4.52$\times$ (Fig.~6(b), Table~XV). The ratio of medians fell from 27.35$\times$ to 6.02$\times$. In both rounds, trial 2 gave the median speedup under each condition. Without the supervisor LLM, trial 2 moved from one to 30 threads in R4, while trial 3 remained at one thread. The R4 paired ratio for trial 3 was 12.35$\times$.\par
\subtopic{(c) Qwen 1 GPU}
In Fig.~6(c) and Table~XVI, the two maxima are far apart in R4, yet the median markers lie at nearly the same height. The ratio of medians was 1.01$\times$. Trial 2 gave the maximum in both conditions and had a paired ratio of 8.53$\times$. In trials 1 and 3, both versions used one thread, and the corresponding ratios were 1.03$\times$ and 0.95$\times$.\par
\end{multicols}
\par\smallskip\noindent{\fontsize{8.2}{9.8}\selectfont Tables~XXXI and XXXII give runtimes and settings by trial. In each round, seven of the nine pairs favored the supervisor LLM.\par}

\clearpage

\fontsize{9.8}{12.15}\selectfont
\begingroup\subsection{Discussion}\label{sec:199}\endgroup
\topic{1) Changes from the First to the Final Round}
\par\addvspace{4pt}\noindent\begin{minipage}{\linewidth}\centering\refstepcounter{table}\label{tab:17}\fontsize{8}{9.3}\selectfont TABLE \thetable\hspace{.58em}R4/R1 Speedup Ratios ($\times$). Each Cell Lists the Ratio of Medians Followed by the Median of the Three Trial Ratios.\par\vspace{2pt}
\fontsize{8.6}{10.3}\selectfont
\setlength{\tabcolsep}{1.6pt}\renewcommand{\arraystretch}{1.21}\begin{tabular}{>{\centering\arraybackslash}p{\dimexpr0.140\linewidth-2\tabcolsep\relax}>{\centering\arraybackslash}p{\dimexpr0.190\linewidth-2\tabcolsep\relax}>{\centering\arraybackslash}p{\dimexpr0.280\linewidth-2\tabcolsep\relax}>{\centering\arraybackslash}p{\dimexpr0.280\linewidth-2\tabcolsep\relax}>{\centering\arraybackslash}p{\dimexpr0.110\linewidth-2\tabcolsep\relax}}\toprule
\rowcolor{headGray}\textbf{Problem} & \textbf{Configuration} & \textbf{Without supervisor LLM} & \textbf{With supervisor LLM} & \textbf{Table} \\\midrule
 Himeno & Codex & 1.32 / 1.17 & 1.24 / 1.24 & VIII \\
\rowcolor{softGray}Himeno & Qwen 4 GPU & 1.05 / 1.06 & 1.11 / 1.18 & IX \\
Himeno & Qwen 1 GPU & 0.98 / 1.00 & 1.88 / 1.53 & X \\
\rowcolor{softGray}GEMM & Codex & 1.18 / 1.23 & 1.14 / 1.13 & XI \\
GEMM & Qwen 4 GPU & 1.09 / 1.09 & 1.42 / 1.52 & XII \\
\rowcolor{softGray}GEMM & Qwen 1 GPU & 1.22 / 1.18 & 1.36 / 1.49 & XIII \\
NAS-CG & Codex & 1.07 / 1.08 & 1.03 / 1.02 & XIV \\
\rowcolor{softGray}NAS-CG & Qwen 4 GPU & 4.43 / 1.49 & 1.59 / 1.77 & XV \\
NAS-CG & Qwen 1 GPU & 0.98 / 1.00 & 0.99 / 1.00 & XVI \\
\bottomrule\end{tabular}\par\end{minipage}\par\addvspace{4pt}
\vspace{9pt}
\begin{multicols}{2}
Table~XVII compares R4 with R1 within each condition. In seven of nine combinations, median speedup increased under both conditions. For Himeno, seven of nine trials improved without the supervisor LLM and eight of nine with it. Under each condition, all nine GEMM trials and eight of nine NAS-CG trials improved.\par
 A larger gain from R1 to R4 need not imply better final performance. For NAS-CG with Qwen 4 GPU, the R4/R1 ratio of medians was 4.43$\times$ without the supervisor LLM and 1.59$\times$ with it. The search with the supervisor had already achieved a higher median speedup in R1 (Table~XV). Despite its smaller subsequent gain, it finished at 27.17$\times$ the baseline speed, compared with 4.52$\times$ without the supervisor.\par
\topic{2) Computation and Tuning Choices}
Ansel et~al. used OpenTuner to search GCC options and reported different speedups for four programs, including an FFT and matrix multiplication~\cite{opentuner}. To see how the most effective changes varied by problem, we examined the largest gain between consecutive rounds in each condition (Table~XVIII). The main changes involved updates to consecutive grid points in Himeno, loop partitioning in GEMM, and the degree of parallelism in NAS-CG.\par
\topic{3) Division of Labor and Strategy Proposals}
Hayashi et~al.~\cite{vibecodehpc} compared single-agent and multi-agent optimization and reported examples of gains from collaboration. We kept the team of one PM, two PGs, and one SE fixed and varied whether a separate model advised them. The team submitted 1,440 candidates without the supervisor LLM and 1,379 with it. Each condition yielded 178 improvements to the formal record. These occurred in 59 rounds without the supervisor and 68 with it. The changes involved both code and runtime settings.\par
\end{multicols}
\medskip
\par\addvspace{4pt}\noindent\begin{minipage}{\linewidth}\centering\refstepcounter{table}\label{tab:18}\fontsize{8}{9.3}\selectfont TABLE \thetable\hspace{.58em}Largest Gain Between Consecutive Rounds Among 27 Intervals per Benchmark and Condition. Before and After Values Are in GFLOP/s for Himeno and Seconds for GEMM and NAS-CG.\par\vspace{2pt}
\fontsize{8.6}{10.4}\selectfont
\setlength{\tabcolsep}{1.6pt}\renewcommand{\arraystretch}{1.17}\begin{tabular}{>{\centering\arraybackslash}p{\dimexpr0.120\linewidth-2\tabcolsep\relax}>{\centering\arraybackslash}p{\dimexpr0.220\linewidth-2\tabcolsep\relax}>{\centering\arraybackslash}p{\dimexpr0.200\linewidth-2\tabcolsep\relax}>{\centering\arraybackslash}p{\dimexpr0.130\linewidth-2\tabcolsep\relax}>{\centering\arraybackslash}p{\dimexpr0.110\linewidth-2\tabcolsep\relax}>{\centering\arraybackslash}p{\dimexpr0.110\linewidth-2\tabcolsep\relax}>{\centering\arraybackslash}p{\dimexpr0.110\linewidth-2\tabcolsep\relax}}\toprule
\rowcolor{headGray}\textbf{Problem} & \textbf{Condition} & \textbf{Config. / Trial} & \textbf{Interval} & \textbf{Before} & \textbf{After} & \textbf{Gain ($\times$)} \\\midrule
 Himeno & Without supervisor LLM & Qwen 4 GPU / 3 & R2→R3 & 5.28 & 12.05 & 2.28 \\
\rowcolor{softGray}Himeno & With supervisor LLM & Qwen 1 GPU / 3 & R3→R4 & 5.16 & 9.38 & 1.82 \\
GEMM & Without supervisor LLM & Codex / 1 & R1→R2 & 8.27 & 6.11 & 1.35 \\
\rowcolor{softGray}GEMM & With supervisor LLM & Qwen 1 GPU / 1 & R2→R3 & 9.45 & 6.38 & 1.48 \\
NAS-CG & Without supervisor LLM & Qwen 4 GPU / 2 & R3→R4 & 50.33 & 10.95 & 4.60 \\
\rowcolor{softGray}NAS-CG & With supervisor LLM & Qwen 4 GPU / 3 & R1→R2 & 48.55 & 3.83 & 12.68 \\
\bottomrule\end{tabular}\par\end{minipage}\par\addvspace{4pt}
\vspace{9pt}
\begin{multicols}{2}
\topic{4) Factors Behind Performance Differences With and Without the Supervisor LLM}
Table~XVIII links the largest Himeno gains in both conditions to loops over consecutive grid points. Without the supervisor LLM, performance rose by a factor of 2.28 when the code added a directive about loop-carried dependencies. With the supervisor, performance rose by a factor of 1.82 when arrays and a loop replaced separate variables for four points. Neither version used explicit thread parallelism.\par
 For GEMM, the largest gains coincided with task partitioning without the supervisor LLM (1.35$\times$) and processing two inner-product terms at a time with it (1.48$\times$). In both conditions, all nine trials ran faster in R4 than in R1. In R4, eight of the nine pairs favored the supervisor.\par
\end{multicols}

\clearpage

\fontsize{9.5}{11.4}\selectfont
\begin{multicols}{2}
NAS-CG allowed changes to the thread count in R1 and R2. From R3 onward, a trial that began a round with an accepted parallel CSR version had to keep its thread count fixed. All 72 independent evaluations used CSR. Across the three benchmarks, 34 of 216 rounds had no submissions. All 34 were NAS-CG rounds, including 26 in R3 or R4.\par
\par\addvspace{4pt}\noindent\begin{minipage}{\linewidth}\centering\refstepcounter{table}\label{tab:19}\fontsize{8}{9.3}\selectfont TABLE \thetable\hspace{.58em}NAS-CG, Qwen 4 GPU, Trial 2. Thread Counts in Parentheses.\par\vspace{2pt}
\fontsize{7.9}{9.5}\selectfont
\setlength{\tabcolsep}{1.6pt}\renewcommand{\arraystretch}{1.1}\begin{tabular}{>{\centering\arraybackslash}p{\dimexpr0.130\linewidth-2\tabcolsep\relax}>{\centering\arraybackslash}p{\dimexpr0.340\linewidth-2\tabcolsep\relax}>{\centering\arraybackslash}p{\dimexpr0.340\linewidth-2\tabcolsep\relax}>{\centering\arraybackslash}p{\dimexpr0.190\linewidth-2\tabcolsep\relax}}\toprule
\rowcolor{headGray}\textbf{Round} & \textbf{Without supervisor LLM (s)} & \textbf{With supervisor LLM (s)} & \textbf{Paired ratio} \\\midrule
 R1 & 48.53 (1) & 2.82 (25) & 17.21 \\
R2 & 49.86 (1) & 1.85 (150) & 26.95 \\
R3 & 50.33 (1) & 1.84 (150) & 27.35 \\
R4 & 10.95 (30) & 1.82 (150) & 6.02 \\
\bottomrule\end{tabular}\par\end{minipage}\par\addvspace{4pt}
The largest paired ratio in all 108 comparisons occurred in R3 of the trial pair in Table~XIX. Both trials retained their R2 versions. Remeasurement took 50.33~s on one thread without the supervisor LLM and 1.84~s on 150 threads with it, giving a ratio of 27.35$\times$. The gap narrowed to 6.02$\times$ in R4 when the trial without the supervisor adopted a 30-thread version.\par
\topic{5) Why the Order of Aggregation Matters}
The ratio of medians can compare different trials. In R1 of GEMM with Qwen 1 GPU, trial 1 supplied the median speedup with the supervisor LLM and trial 2 supplied it without the supervisor. Their ratio was 1.06$\times$. Matching trials by number gave a different picture. Only trial 3 favored the supervisor, and the median paired ratio was 0.94$\times$ (Tables~XIII, XXVII, and XXVIII). Table~VII reports both measures for R4.\par
 The same issue arises when comparing rounds within a condition. For NAS-CG with Qwen 4 GPU without the supervisor LLM, trial 2 supplied both the R1 and R4 medians. Its thread count rose from one to 30, and its speedup increased by a factor of 4.43. The median of the three trial ratios was 1.49$\times$, the gain in trial 1 (Table~XVII).\par
\topic{6) Persistence of Performance Gains}
Exactly 22 of 27 pairs favored the supervisor LLM in each round, but the set of 22 changed. Of the 22 that favored it in R1, 19 also favored it in R4. Three switched to favoring the trial without the supervisor, and three of the other five pairs switched in the opposite direction.\par
 The supervisor's advantage persisted in all four rounds in 18 of those 19 pairs (seven Himeno, five GEMM, and six NAS-CG). In the remaining pair, GEMM trial 2 with Qwen 4 GPU, the paired ratio dipped below 1$\times$ only in R2. The four ratios were 1.19$\times$, 0.99$\times$, 1.42$\times$, and 1.49$\times$. The code ran faster without the supervisor in all four rounds in just two cases, GEMM trial 2 with Qwen 1 GPU and NAS-CG trial 2 with Codex.\par
 In total, the faster condition changed at least once in seven pairs. Remeasuring unchanged code could reverse the ranking. In NAS-CG trial 1 with Qwen 1 GPU, for example, each trial retained its R1 code and settings and ran on one thread. The faster condition alternated from round to round.\par
 We checked whether the timing rule changed which condition was faster. In 21 of 108 comparisons, one condition used one run and the other used three. Recomputing the results using only the first run in each condition preserved the ranking in all 108 comparisons. In R4 of NAS-CG, the median paired ratio was 1.57$\times$ under the prescribed timing rule and 1.64$\times$ using the first run.\par
\topic{7) Prior Records and Search Time}
Equal candidate generation budgets do not guarantee equal time to reach a performance target. That time also depends on the availability of the prior R1 record.\par
 The supervisor can analyze an existing record immediately. If the record must first be collected, the time to run R1 without the supervisor LLM also enters the total.\par
 Each trial had two hours for candidate generation. The first recommendation for each pair used the record from the 30-minute R1 search without the supervisor. Preparing all 27 initial recommendations took a further 1,431.60~s.\par
 Pending jobs could also extend a round. Of 102 results returned after the generation deadline, 11 improved the formal record. Each counted toward the final acceptance decision for its round.\par
\topic{8) Separating or Combining the PM and Supervisor LLM Roles}
Separating the roles lets a second model independently review the PM's proposals against measurements of both accepted and rejected candidates. We can choose the inference model and time budget independently for the PM, which repeatedly proposes implementations during a round, and the supervisor LLM, which examines hypotheses before each round.\par
 Late in R1 of the GEMM trial in Fig.~1, the PM proposed transposing 4$\times$4 blocks when moving data between matrix C and a work array. Before R2, the supervisor LLM focused on the time saved by increasing the number of inner-product terms processed together from two to four. It asked one PG to try eight terms and the other to prescale each element of matrix A.\par
 Combining the roles could let the PM use its reasoning about earlier decisions to plan the next round. A PM that also performs the analysis before each round can consult the reasons for setting an idea aside and reconsider it only when conditions change. Using the same history from analysis through instructions to the PGs could also reduce the delays involved in preparing materials for another session and relaying advice.\par
 In our experiment, the PM working without the supervisor LLM saw only its own trial's history. In a combined design, the PM would also analyze R1 of the prior trial. The mean of 73.43~s per recommendation includes analysis time that the combined design would still require. We plan to compare the two designs by timing analysis and communication separately.\par
\end{multicols}

\clearpage

\fontsize{9.18}{10.95}\selectfont
\begin{multicols}{2}
\begingroup\section{Related Work}\label{sec:240}\endgroup
\begingroup\subsection{Software Auto-Tuning and Search Strategies}\label{sec:241}\endgroup
 FIBER~\cite{fiber} distinguishes tuning at installation, before invocation, and at runtime. Its authors evaluated the framework on eigensolver kernels. Timing also matters here. The supervisor advises the team before a round, and the PM revises plans as measurements arrive.\par
ABCLibScript~\cite{abclibscript} uses directives to specify where to tune numerical software. Katagiri et~al.~\cite{ppopenat} applied ppOpen-AT to a finite difference method on Xeon Phi, tuning loop transformations and the packing and unpacking of communication data. Our search explored task partitioning in GEMM and ways to update consecutive grid points in Himeno (Table~XVIII, Appendices A and B).\par
Katagiri and Takahashi~\cite{japanese-at} discussed AT languages and FFT tuning. Our search procedure was common to all problems (Fig.~3), but the permitted changes and numerical checks depended on the problem. For NAS-CG, R1 and R2 required CSR. From R3 onward, a change of storage format required prior acceptance of a parallel CSR version.\par
OpenTuner~\cite{opentuner} combines search methods and adjusts the number of trials allocated to each based on past performance. Ansor~\cite{ansor} generates tensor program candidates hierarchically and combines a learned cost model with evolutionary search. Both methods allocate a limited budget of evaluations.\par
 We fixed the time for generating candidates at 30~minutes per round. Candidate runtimes and queue delays therefore affected how many candidates could be evaluated. The agents submitted 2,819 candidates in total. Each recommendation took an additional 73.43~s on average.\par
\begingroup\subsection{Agent Roles and Reflection in Natural Language}\label{sec:247}\endgroup
MapCoder~\cite{mapcoder} distributes tasks from planning through debugging among multiple agents. VibeCodeHPC~\cite{vibecodehpc} also assigns specialists according to the target hardware. In our experiments, the PM proposed changes, the PGs implemented them, and the SE reviewed the code. The experiment controller applied the same problem-specific validation rules and tolerances to both conditions.\par
In Self-Refine~\cite{self-refine}, a model critiques and iteratively revises its own output. Reflexion~\cite{reflexion} records experience in natural language to guide the next trial. In our system, the supervisor reviews implementations and measurements in a new session before each round. It first analyzes R1 of the prior trial and subsequently draws on the current trial's history.\par
\begingroup\subsection{Learning and Evaluating Code Optimizations}\label{sec:250}\endgroup
Shypula et~al.~\cite{code-edits} collected pairs of competitive programming solutions before and after optimization and evaluated performance with gem5. KernelBench~\cite{kernelbench} measures the fraction of tasks for which GPU kernels meet both correctness and speedup thresholds. We independently remeasured validated code on the target machine. Reporting both the median and the range reveals differences across trials. For Himeno with Qwen 4 GPU, the R4 median speedup was higher with the supervisor LLM, but the maximum was higher without it (Table~IX).\par
\begingroup\subsection{Code Generation from Measurements and Related Code}\label{sec:252}\endgroup
 Hong et~al.'s Autocomp~\cite{autocomp} incorporates knowledge of tensor accelerators into planning and uses validation results and performance measurements on the target machine to guide subsequent code generation. For GEMM, our supervisor suggested moving the remainder test and changing the unrolling factor of the inner-product loop (Appendix~B.4).\par
 In RepoCoder~\cite{repocoder}, Zhang et~al. alternate retrieval and code completion. Each completion guides the next retrieval. Our supervisor uses the code accepted in a prior trial and its R1 measurements to suggest the first change to try from the common baseline (Fig.~1).\par
\begingroup\subsection{Multi-Agent Supervision and Search Strategy Updates}\label{sec:255}\endgroup
 The SupervisorAgent system of Lin et~al.~\cite{supervisoragent} monitors interactions between agents and tools at runtime, advising agents and checking results as needed. On the GAIA validation set, Smolagent with GPT-4.1 achieved a pass@1 of 50.91\% both with and without supervision. Mean token consumption, including supervision, fell by 29.68\%~\cite{supervisoragent}.\par
 Our supervisor acts on a fixed schedule, once before each round from R1 through R4. We kept agent roles and acceptance rules constant, measured performance on a CPU node, and recorded advice time separately from candidate generation time (Section~IV-A).\par
\end{multicols}
\begingroup\subsection{Comparisons Suggested by Prior Work}\label{sec:259}\endgroup
\par\addvspace{4pt}\noindent\begin{minipage}{\linewidth}\centering\refstepcounter{table}\label{tab:20}\fontsize{8}{9.3}\selectfont TABLE \thetable\hspace{.58em}Prior Work and Proposed Comparisons\par\vspace{2pt}
\fontsize{8.1}{9.9}\selectfont
\setlength{\tabcolsep}{1.6pt}\renewcommand{\arraystretch}{1.1}\begin{tabular}{>{\raggedright\arraybackslash}p{\dimexpr0.160\linewidth-2\tabcolsep\relax}>{\raggedright\arraybackslash}p{\dimexpr0.350\linewidth-2\tabcolsep\relax}>{\raggedright\arraybackslash}p{\dimexpr0.490\linewidth-2\tabcolsep\relax}}\toprule
\rowcolor{headGray}\textbf{Aspect} & \textbf{Prior work} & \textbf{Proposed comparison} \\\midrule
Search budget & Use search history or cost estimates~\cite{opentuner},~\cite{ansor}. & Record runs and elapsed time by strategy and compare gains per unit time. \\
\rowcolor{softGray}Reflection & Use self-critique or recall prior experience~\cite{self-refine},~\cite{reflexion}. & Compare self-review and advice from a separate model at equal inference budgets. \\
Stability & Use simulation or performance thresholds~\cite{code-edits},~\cite{kernelbench}. & Remeasure fixed code and repeat searches to separate timing variation from variation across searches. \\
\rowcolor{softGray}Domain knowledge & Use hardware knowledge or related code~\cite{autocomp},~\cite{repocoder}. & Vary only the input information and track changes in subsequent proposals and acceptance rates. \\
Timing & Intervene on detecting anomalies or repetition at runtime~\cite{supervisoragent}. & Compare token use and performance for periodic interventions and interventions when progress stalls. \\
\bottomrule\end{tabular}\par\end{minipage}\par\addvspace{4pt}
Table~XX suggests a test of when to intervene. Starting from the same state after R1, we could compare two policies at equal inference budgets. One would provide advice before every subsequent round. The other would do so only if the preceding round ended without a new formal record.\par

\clearpage

\fontsize{9.5}{11.4}\selectfont
\begin{multicols}{2}
\begingroup\section{Conclusion}\label{sec:263}\endgroup
 In VibeCodeHPC, the supervisor LLM used the R1 record of a prior trial to guide a new search from the same baseline. In R4, all nine combinations of benchmark and generation configuration had higher median speedup with the supervisor. The code ran faster with the supervisor in 22 of 27 pairs. Median paired ratios were 1.14$\times$ for Himeno, 1.17$\times$ for GEMM, and 1.57$\times$ for NAS-CG.\par
 The early advantage usually persisted. Of the 22 pairs favoring the supervisor in R1, 19 also favored it in R4 and 18 favored it throughout. Every GEMM trial ran faster in R4 than in R1 under both conditions. The largest paired ratio, 27.35$\times$, occurred in NAS-CG in R3, when we remeasured the 150-thread version accepted in R2 and the single-thread baseline.\par
 Future work will quantify uncertainty in these estimates. The 108 comparisons came from tracking 27 trial pairs over four rounds, with three pairs per benchmark and configuration. We will collect more independent pairs and estimate confidence intervals for the median paired ratio, accounting for correlations within trials and variation across repeated measurements.\par
 We also plan to examine the contributions of prior information and inference time. In one condition, we will give the same R1 record directly to the PM. In another, we will use the time spent preparing advice to generate candidates. We will match the available information and total time, vary the order of conditions, and compare both the time to reach a target and the fraction of trials that reach it.\par
\section*{Acknowledgment}
This work was supported by the JST Research and Development Program for Next-generation Edge AI Semiconductors under Grant JPMJES2511. It was also supported by the Joint Usage/Research Center for Interdisciplinary Large-scale Information Infrastructures (JHPCN) under Project ID jh260017.\par
The authors directed and supervised the use of generative AI assistants (Anthropic Claude and OpenAI Codex) to draft and translate portions of this manuscript, write figure-generation scripts, and assist with experimental code development. The authors designed the study and verified and approved all methods, results, and claims. They take full responsibility for the contents of this manuscript.\par

\end{multicols}

\clearpage

\fontsize{10.3}{12.9}\selectfont
\pdfbookmark[1]{Appendix A. Himeno Implementations and Measurements}{app298}\par\begingroup\centering\large\bfseries Appendix~A. Himeno Implementations and Measurements\par\endgroup\smallskip
Tables~XXI and XXII list the five largest gains over the previous formal record in each condition. Tables~XXIII and XXIV report independent evaluations for every round. We adjusted line breaks and indentation in the excerpts to fit the columns.\par
 Table~XVIII identifies the largest gain between consecutive rounds for each condition. We compare the versions accepted in those rounds, then examine the fastest R1 versions, the largest paired ratios, individual record improvements, and the full set of independent measurements.\par
\medskip
\par\noindent\begin{minipage}[t]{.487\linewidth}\raggedright\vspace{0pt}
\topic{A.1 Without the Supervisor LLM --- Largest Gain Between Rounds}
In Qwen 4 GPU trial 3, performance rose from 5.28~GFLOP/s in R2 to 12.05~GFLOP/s in R3, a 2.28$\times$ gain. Both versions used a row buffer. The R3 version added GCC's ivdep directive to the innermost loop. The directive informs the compiler about loop-carried dependencies. The 2.28$\times$ ratio compares the versions accepted in the two rounds.\par
\listingtitle{Accepted version in R2}
\begingroup
\begin{Code}
for (k = 1; k < kmax; k++) {
\end{Code}
\endgroup
\listingtitle{Accepted version in R3}
\begingroup
\begin{Code}
#pragma GCC ivdep
for (k = 1; k < kmax; k++) {
\end{Code}
\endgroup
\end{minipage}\hfill\begin{minipage}[t]{.487\linewidth}\raggedright\vspace{0pt}
\topic{A.2 With the Supervisor LLM --- Largest Gain Between Rounds}
In Qwen 1 GPU trial 3, performance rose from 5.16~GFLOP/s in R3 to 9.38~GFLOP/s in R4, a 1.82$\times$ gain. The R3 version used separate variables for the center values and updates of four consecutive points. The R4 version stored each set in a four-element array and iterated over index t. Expressing the same four updates differently can change the opportunities for compiler optimization.\par
\listingtitle{Accepted version in R3}
\begingroup
\begin{Code}
float ss_0, ss_1, ss_2, ss_3;
float pctr_0 = pm[pp0];
float pctr_1 = pm[pp1];
float pctr_2 = pm[pp2];
float pctr_3 = pm[pp3];
\end{Code}
\endgroup
\listingtitle{Accepted version in R4}
\begingroup
\begin{Code}
float pctr_arr[4];
float ss_arr[4];
int pw2_base = base_w2 + kk;
for (t = 0; t < 4; t++) {
\end{Code}
\endgroup
\end{minipage}\par\medskip
\topic{A.3 Fastest Accepted Versions in the Independent R1 Evaluation}
For each condition, we selected the fastest version among the nine independent R1 evaluations. The two versions can come from different trials, so this comparison measures the best performance attained in each condition.\par
\par\noindent\begin{minipage}[t]{.487\linewidth}\raggedright\vspace{0pt}
\subtopic{Without the supervisor LLM, Codex, trial 2}
Independent evaluation yielded 13.55~GFLOP/s, a speedup over the baseline of 3.17$\times$. The code kept residuals for two stages separate and used a SIMD directive to update consecutive points.\par
\listingtitle{Excerpt from the fastest R1 version}
\begingroup
\begin{Code}
#pragma omp simd simdlen(simd_width)
for (int lane = 0; lane < count; ++lane) {
  const int k = begin + lane;
\end{Code}
\endgroup
\end{minipage}\hfill\begin{minipage}[t]{.487\linewidth}\raggedright\vspace{0pt}
\subtopic{With the supervisor LLM, Codex, trial 2}
Independent evaluation yielded 15.57~GFLOP/s, a speedup over the baseline of 3.65$\times$. The code summed squared residuals in order using updates stored in a work array.\par
\listingtitle{Excerpt from the fastest R1 version}
\begingroup
\begin{Code}
for (int lane = 0; lane < count; ++lane)
  gosa += ss_block[lane]*ss_block[lane];
\end{Code}
\endgroup
\end{minipage}\par\medskip

\clearpage

\fontsize{9.9}{12.2}\selectfont
\topic{A.4 Largest Paired Ratio by Generation Configuration for Himeno}
For each configuration, we selected the largest paired ratio among 12 comparisons (three trial pairs over four rounds). To obtain the percentage gain, we subtracted 1 from the unrounded paired ratio and multiplied by 100. For aggregate R4 results, see Table~VII.\par
\begin{multicols}{2}
\subtopic{Codex, trial 3, R2 --- 1.44$\times$}
Performance was 12.69~GFLOP/s without the supervisor LLM and 18.26~GFLOP/s with it, a gain of 43.93\%. Without the supervisor, the R1 code used four-point SIMD operations and accumulated residuals. In its initial advice, the supervisor asked PG1.1 to separate updates from residual accumulation and PG1.2 to defer write-back by one plane. With the supervisor, the R1 code used prefetching. For R2, the supervisor proposed fusing updates and alternating pressure arrays. The accepted code reordered four elements and used four residual accumulators. The R2 code without the supervisor selected segments that allowed aligned access. Both conditions improved their formal records in R3. The R4 paired ratio was 1.15$\times$.\par
\subtopic{Qwen 4 GPU, trial 3, R1 --- 2.00$\times$}
Performance was 4.47~GFLOP/s without the supervisor LLM and 8.94~GFLOP/s with it, a gain of 99.99\%. Without the supervisor, the R1 code held neighboring pressure values in variables. The supervisor suggested that PG1.1 separate the computation of updates from residual accumulation over 16 consecutive points and that PG1.2 delay write-back by one plane. The accepted version with the supervisor stored updates in a 16-element work array and accumulated residuals in order. The paired ratio was 1.91$\times$ in R2. The version without the supervisor became faster in R3, reaching 12.05~GFLOP/s. The R4 ratio was 0.93$\times$.\par
\subtopic{Qwen 1 GPU, trial 1, R3 --- 2.43$\times$}
Performance was 4.20~GFLOP/s without the supervisor LLM and 10.23~GFLOP/s with it, a gain of 143.41\%. The trial without the supervisor retained the baseline from R1 through R4. The supervisor initially asked PG1.1 to vectorize along the contiguous dimension and PG1.2 to keep the parallel region active. With the supervisor, the R1 code processed two points at a time. The R2 version used four-point updates and sequential accumulation. For R3, the supervisor proposed vectorizing copies and partitioning planes. The formal record stayed at its R2 value. The paired ratio peaked in R3, when we remeasured the two R2 versions. It fell to 2.28$\times$ in R4.\par
\end{multicols}
\topic{Formal Record Improvements and Code Examples}
Tables~XXI and XXII rank candidates by their gain over the preceding formal record. Each excerpt shows the candidate in the first row. Another candidate could supersede it before the end of the round.\par
\par\noindent\begin{minipage}[t]{.487\linewidth}\raggedright\vspace{0pt}
\par\addvspace{4pt}\noindent\begin{minipage}{\linewidth}\centering\refstepcounter{table}\label{tab:21}\fontsize{8}{9.3}\selectfont TABLE \thetable\\[1pt]Himeno Without the Supervisor LLM. Top 5 of 46 Formal Record Improvements\par\vspace{2pt}
\fontsize{8}{9.7}\selectfont
\setlength{\tabcolsep}{1.1pt}\renewcommand{\arraystretch}{1.13}\begin{tabular}{>{\centering\arraybackslash}p{\dimexpr0.250\linewidth-2\tabcolsep\relax}>{\centering\arraybackslash}p{\dimexpr0.120\linewidth-2\tabcolsep\relax}>{\centering\arraybackslash}p{\dimexpr0.140\linewidth-2\tabcolsep\relax}>{\centering\arraybackslash}p{\dimexpr0.170\linewidth-2\tabcolsep\relax}>{\centering\arraybackslash}p{\dimexpr0.170\linewidth-2\tabcolsep\relax}>{\centering\arraybackslash}p{\dimexpr0.150\linewidth-2\tabcolsep\relax}}\toprule
\rowcolor{headGray}\textbf{Config.} & \textbf{Trial} & \textbf{Round} & \textbf{Before} & \textbf{After} & \textbf{Gain} \\\midrule
 Codex & 1 & R1 & 4.43 & 11.39 & 2.57 \\
Codex & 3 & R1 & 4.28 & 10.63 & 2.48 \\
Codex & 2 & R1 & 4.27 & 9.56 & 2.24 \\
Qwen 4 GPU & 3 & R3 & 5.36 & 11.43 & 2.13 \\
Qwen 4 GPU & 3 & R2 & 4.58 & 5.36 & 1.17 \\
\bottomrule\end{tabular}\par\end{minipage}\par\addvspace{4pt}
\par\smallskip\noindent{\fontsize{8.2}{9.8}\selectfont Before and after values are in GFLOP/s.\par}
\listingtitle{First candidate in Table~XXI}
\begingroup
\begin{Code}
#pragma omp simd simdlen(4)
          for (int lane = 0; lane < 4; ++lane) {
            const int kk = k + lane;
\end{Code}
\endgroup
\end{minipage}\hfill%
\begin{minipage}[t]{.487\linewidth}\raggedright\vspace{0pt}
\par\addvspace{4pt}\noindent\begin{minipage}{\linewidth}\centering\refstepcounter{table}\label{tab:22}\fontsize{8}{9.3}\selectfont TABLE \thetable\\[1pt]Himeno With the Supervisor LLM. Top 5 of 47 Formal Record Improvements\par\vspace{2pt}
\fontsize{8}{9.7}\selectfont
\setlength{\tabcolsep}{1.1pt}\renewcommand{\arraystretch}{1.13}\begin{tabular}{>{\centering\arraybackslash}p{\dimexpr0.250\linewidth-2\tabcolsep\relax}>{\centering\arraybackslash}p{\dimexpr0.120\linewidth-2\tabcolsep\relax}>{\centering\arraybackslash}p{\dimexpr0.140\linewidth-2\tabcolsep\relax}>{\centering\arraybackslash}p{\dimexpr0.170\linewidth-2\tabcolsep\relax}>{\centering\arraybackslash}p{\dimexpr0.170\linewidth-2\tabcolsep\relax}>{\centering\arraybackslash}p{\dimexpr0.150\linewidth-2\tabcolsep\relax}}\toprule
\rowcolor{headGray}\textbf{Config.} & \textbf{Trial} & \textbf{Round} & \textbf{Before} & \textbf{After} & \textbf{Gain} \\\midrule
 Codex & 1 & R1 & 4.27 & 12.07 & 2.83 \\
Codex & 3 & R1 & 4.27 & 10.73 & 2.51 \\
Codex & 2 & R1 & 4.27 & 9.22 & 2.16 \\
Qwen 4 GPU & 3 & R1 & 4.32 & 9.19 & 2.13 \\
Qwen 1 GPU & 3 & R4 & 5.10 & 9.34 & 1.83 \\
\bottomrule\end{tabular}\par\end{minipage}\par\addvspace{4pt}
\par\smallskip\noindent{\fontsize{8.2}{9.8}\selectfont Before and after values are in GFLOP/s.\par}
\listingtitle{First candidate in Table~XXII}
\begingroup
\begin{Code}
#pragma omp simd simdlen(8)
for (int lane = 0; lane < 8; ++lane) {
  const int kk = k + lane;
\end{Code}
\endgroup
\end{minipage}\par
\par\smallskip\noindent{\fontsize{8.2}{9.8}\selectfont We compared each candidate with the formal record at the time its result arrived. We used independent end-of-round measurements to compare paired trials and consecutive rounds.\par}

\clearpage

\fontsize{10}{12.4}\selectfont
\pdfbookmark[2]{Appendix A. Himeno Results of All Independent Evaluations}{app353}\par\begingroup\centering\large\bfseries Appendix~A. Himeno Results of All Independent Evaluations\par\endgroup\smallskip
 Tables~XXIII and XXIV give 36 independent evaluations per condition. We timed each accepted version once for at least 60~s at the end of the round. Performance is in GFLOP/s. Speedup is relative to the baseline.\par
\medskip
\par\noindent\begin{minipage}[t]{.487\linewidth}\raggedright\vspace{0pt}
\par\addvspace{4pt}\noindent\begin{minipage}{\linewidth}\centering\refstepcounter{table}\label{tab:23}\fontsize{8}{9.3}\selectfont TABLE \thetable\\[1pt]Himeno Independent Evaluations Without the Supervisor LLM\par\vspace{2pt}
\fontsize{8}{10.1}\selectfont
\setlength{\tabcolsep}{1.1pt}\renewcommand{\arraystretch}{1.5}\begin{tabular}{>{\centering\arraybackslash}p{\dimexpr0.290\linewidth-2\tabcolsep\relax}>{\centering\arraybackslash}p{\dimexpr0.130\linewidth-2\tabcolsep\relax}>{\centering\arraybackslash}p{\dimexpr0.140\linewidth-2\tabcolsep\relax}>{\centering\arraybackslash}p{\dimexpr0.210\linewidth-2\tabcolsep\relax}>{\centering\arraybackslash}p{\dimexpr0.230\linewidth-2\tabcolsep\relax}}\toprule
\rowcolor{headGray}\textbf{Config.} & \textbf{Trial} & \textbf{Round} & \textbf{GFLOP/s} & \textbf{Speedup} \\\midrule
 Codex & 1 & R1 & 12.02 & 2.82 \\
Codex & 1 & R2 & 12.54 & 2.94 \\
Codex & 1 & R3 & 14.25 & 3.34 \\
\rowcolor{softGray}Codex & 1 & R4 & 13.84 & 3.24 \\
Codex & 2 & R1 & 13.55 & 3.17 \\
Codex & 2 & R2 & 15.19 & 3.56 \\
Codex & 2 & R3 & 15.26 & 3.57 \\
\rowcolor{softGray}Codex & 2 & R4 & 15.84 & 3.71 \\
Codex & 3 & R1 & 12.02 & 2.81 \\
Codex & 3 & R2 & 12.69 & 2.97 \\
Codex & 3 & R3 & 15.54 & 3.64 \\
\rowcolor{softGray}Codex & 3 & R4 & 15.85 & 3.71 \\
Qwen 4 GPU & 1 & R1 & 4.33 & 1.02 \\
Qwen 4 GPU & 1 & R2 & 4.37 & 1.02 \\
Qwen 4 GPU & 1 & R3 & 4.73 & 1.11 \\
\rowcolor{softGray}Qwen 4 GPU & 1 & R4 & 4.57 & 1.07 \\
Qwen 4 GPU & 2 & R1 & 4.36 & 1.02 \\
Qwen 4 GPU & 2 & R2 & 4.50 & 1.05 \\
Qwen 4 GPU & 2 & R3 & 4.38 & 1.03 \\
\rowcolor{softGray}Qwen 4 GPU & 2 & R4 & 4.53 & 1.06 \\
Qwen 4 GPU & 3 & R1 & 4.47 & 1.05 \\
Qwen 4 GPU & 3 & R2 & 5.28 & 1.24 \\
Qwen 4 GPU & 3 & R3 & 12.05 & 2.82 \\
\rowcolor{softGray}Qwen 4 GPU & 3 & R4 & 12.01 & 2.81 \\
Qwen 1 GPU & 1 & R1 & 4.37 & 1.02 \\
Qwen 1 GPU & 1 & R2 & 4.38 & 1.03 \\
Qwen 1 GPU & 1 & R3 & 4.20 & 0.98 \\
\rowcolor{softGray}Qwen 1 GPU & 1 & R4 & 4.37 & 1.02 \\
Qwen 1 GPU & 2 & R1 & 4.45 & 1.04 \\
Qwen 1 GPU & 2 & R2 & 4.38 & 1.03 \\
Qwen 1 GPU & 2 & R3 & 4.36 & 1.02 \\
\rowcolor{softGray}Qwen 1 GPU & 2 & R4 & 4.51 & 1.06 \\
Qwen 1 GPU & 3 & R1 & 4.51 & 1.06 \\
Qwen 1 GPU & 3 & R2 & 4.29 & 1.01 \\
Qwen 1 GPU & 3 & R3 & 4.43 & 1.04 \\
\rowcolor{softGray}Qwen 1 GPU & 3 & R4 & 4.30 & 1.01 \\
\bottomrule\end{tabular}\par\end{minipage}\par\addvspace{4pt}
\end{minipage}\hfill%
\begin{minipage}[t]{.487\linewidth}\raggedright\vspace{0pt}
\par\addvspace{4pt}\noindent\begin{minipage}{\linewidth}\centering\refstepcounter{table}\label{tab:24}\fontsize{8}{9.3}\selectfont TABLE \thetable\\[1pt]Himeno Independent Evaluations With the Supervisor LLM\par\vspace{2pt}
\fontsize{8}{10.1}\selectfont
\setlength{\tabcolsep}{1.1pt}\renewcommand{\arraystretch}{1.5}\begin{tabular}{>{\centering\arraybackslash}p{\dimexpr0.290\linewidth-2\tabcolsep\relax}>{\centering\arraybackslash}p{\dimexpr0.130\linewidth-2\tabcolsep\relax}>{\centering\arraybackslash}p{\dimexpr0.140\linewidth-2\tabcolsep\relax}>{\centering\arraybackslash}p{\dimexpr0.210\linewidth-2\tabcolsep\relax}>{\centering\arraybackslash}p{\dimexpr0.230\linewidth-2\tabcolsep\relax}}\toprule
\rowcolor{headGray}\textbf{Config.} & \textbf{Trial} & \textbf{Round} & \textbf{GFLOP/s} & \textbf{Speedup} \\\midrule
 Codex & 1 & R1 & 12.53 & 2.93 \\
Codex & 1 & R2 & 12.66 & 2.97 \\
Codex & 1 & R3 & 13.11 & 3.07 \\
\rowcolor{softGray}Codex & 1 & R4 & 11.40 & 2.67 \\
Codex & 2 & R1 & 15.57 & 3.65 \\
Codex & 2 & R2 & 18.57 & 4.35 \\
Codex & 2 & R3 & 18.85 & 4.42 \\
\rowcolor{softGray}Codex & 2 & R4 & 19.86 & 4.65 \\
Codex & 3 & R1 & 14.73 & 3.45 \\
Codex & 3 & R2 & 18.26 & 4.28 \\
Codex & 3 & R3 & 18.46 & 4.32 \\
\rowcolor{softGray}Codex & 3 & R4 & 18.28 & 4.28 \\
Qwen 4 GPU & 1 & R1 & 4.65 & 1.09 \\
Qwen 4 GPU & 1 & R2 & 4.89 & 1.14 \\
Qwen 4 GPU & 1 & R3 & 5.03 & 1.18 \\
\rowcolor{softGray}Qwen 4 GPU & 1 & R4 & 4.98 & 1.17 \\
Qwen 4 GPU & 2 & R1 & 4.39 & 1.03 \\
Qwen 4 GPU & 2 & R2 & 5.11 & 1.20 \\
Qwen 4 GPU & 2 & R3 & 5.09 & 1.19 \\
\rowcolor{softGray}Qwen 4 GPU & 2 & R4 & 5.18 & 1.21 \\
Qwen 4 GPU & 3 & R1 & 8.94 & 2.10 \\
Qwen 4 GPU & 3 & R2 & 10.06 & 2.36 \\
Qwen 4 GPU & 3 & R3 & 10.20 & 2.39 \\
\rowcolor{softGray}Qwen 4 GPU & 3 & R4 & 11.22 & 2.63 \\
Qwen 1 GPU & 1 & R1 & 6.48 & 1.52 \\
Qwen 1 GPU & 1 & R2 & 10.60 & 2.48 \\
Qwen 1 GPU & 1 & R3 & 10.23 & 2.40 \\
\rowcolor{softGray}Qwen 1 GPU & 1 & R4 & 9.94 & 2.33 \\
Qwen 1 GPU & 2 & R1 & 4.48 & 1.05 \\
Qwen 1 GPU & 2 & R2 & 4.99 & 1.17 \\
Qwen 1 GPU & 2 & R3 & 5.10 & 1.20 \\
\rowcolor{softGray}Qwen 1 GPU & 2 & R4 & 5.09 & 1.19 \\
Qwen 1 GPU & 3 & R1 & 4.99 & 1.17 \\
Qwen 1 GPU & 3 & R2 & 5.10 & 1.19 \\
Qwen 1 GPU & 3 & R3 & 5.16 & 1.21 \\
\rowcolor{softGray}Qwen 1 GPU & 3 & R4 & 9.38 & 2.20 \\
\bottomrule\end{tabular}\par\end{minipage}\par\addvspace{4pt}
\end{minipage}\par
\par\smallskip\noindent{\fontsize{8.2}{9.8}\selectfont In Tables~XXIII and XXIV, shading marks R4 of each trial. The code was faster with the supervisor LLM in 32 of 36 comparisons overall and seven of nine pairs in R4.\par}

\clearpage

\fontsize{10}{12.3}\selectfont
\pdfbookmark[1]{Appendix B. GEMM Implementations and Measurements}{app361}\par\begingroup\centering\large\bfseries Appendix~B. GEMM Implementations and Measurements\par\endgroup\smallskip
Tables~XXV and XXVI list the five largest gains over the previous formal record in each condition. Tables~XXVII and XXVIII report independent evaluations for every round. We adjusted line breaks and indentation in the excerpts to fit the columns.\par
 Table~XVIII identifies the largest gain between consecutive rounds for each condition. We compare the versions accepted in those rounds, then examine the fastest R1 versions, the largest paired ratios, individual record improvements, and the full set of independent measurements.\par
\medskip
\par\noindent\begin{minipage}[t]{.487\linewidth}\raggedright\vspace{0pt}
\topic{B.1 Without the Supervisor LLM --- Largest Gain Between Rounds}
In Codex trial 1, runtime fell from 8.27~s in R1 to 6.11~s in R2, a 1.35$\times$ gain. The R1 version collapsed two loops and distributed work statically. The R2 version kept the tile size of eight columns by 128 elements and created one task per tile. Both work assignment and the order of data reuse changed.\par
 The corresponding throughput and speedup over the baseline were 15.47~GFLOP/s and 4.80$\times$ in R1 and 20.94~GFLOP/s and 6.49$\times$ in R2.\par
\listingtitle{Accepted version in R1}
\begingroup
\begin{Code}
!$omp do collapse(2) schedule(static)
        do j_first = 1, _PB_NJ, j_block_size
          do i_first = 1, _PB_NI, i_block_size
\end{Code}
\endgroup
\listingtitle{Accepted version in R2}
\begingroup
\begin{Code}
!$omp single
!$omp taskgroup
        do j_tile = 1, j_tile_count
          j_first = 1 + (j_tile - 1) *
    j_block_size
\end{Code}
\endgroup
\end{minipage}\hfill\begin{minipage}[t]{.487\linewidth}\raggedright\vspace{0pt}
\topic{B.2 With the Supervisor LLM --- Largest Gain Between Rounds}
In Qwen 1 GPU trial 1, runtime fell from 9.45~s in R2 to 6.38~s in R3, a 1.48$\times$ gain. Both versions used sequential blocking with a basic width of 32. The R2 loop advanced by one inner-product term per iteration. The R3 loop advanced by two and adjusted the second index at the end of the block.\par
 The corresponding throughput and speedup over the baseline were 13.54~GFLOP/s and 4.20$\times$ in R2 and 20.07~GFLOP/s and 6.22$\times$ in R3.\par
\listingtitle{Accepted version in R2}
\begingroup
\begin{Code}
do k = kt, k1
  do jj = 1, jcnt
    bvec(jj) = b(jt + jj - 1, k)
  end do
\end{Code}
\endgroup
\listingtitle{Accepted version in R3}
\begingroup
\begin{Code}
do kp = 1, kc, 2
  k0 = kt + kp - 1
  k2 = min(k0 + 1, k1)
\end{Code}
\endgroup
\end{minipage}\par\medskip
\topic{B.3 Fastest Accepted Versions in the Independent R1 Evaluation}
For each condition, we selected the fastest version among the nine independent R1 evaluations. The two versions can come from different trials, so this comparison measures the best performance attained in each condition.\par
\par\noindent\begin{minipage}[t]{.487\linewidth}\raggedright\vspace{0pt}
\subtopic{Without the supervisor LLM, Codex, trial 3}
Independent evaluation took 6.55~s, a speedup over the baseline of 6.06$\times$ and a throughput of 19.53~GFLOP/s. The code processed four inner-product terms at a time and scaled the matrix elements.\par
\listingtitle{Excerpt from the fastest R1 version}
\begingroup
\begin{Code}
do k = k_first, k_tail - 1, 4
  alpha_a1 = alpha * a(k, i)
  alpha_a2 = alpha * a(k + 1, i)
  alpha_a3 = alpha * a(k + 2, i)
  alpha_a4 = alpha * a(k + 3, i)
\end{Code}
\endgroup
\end{minipage}\hfill\begin{minipage}[t]{.487\linewidth}\raggedright\vspace{0pt}
\subtopic{With the supervisor LLM, Codex, trial 1}
Independent evaluation took 5.39~s, a speedup over the baseline of 7.36$\times$ and a throughput of 23.73~GFLOP/s. The code used blocks of 16 columns by 96 rows and scaled the packed elements. The same version took 5.40~s in formal testing (Fig.~1, lower panel).\par
\listingtitle{Excerpt from the fastest R1 version}
\begingroup
\begin{Code}
            do k = 1, k_full, k_group
!$omp simd
              do i_local = 1, i_count
                scaled_a(i_local, 1) = alpha *
    packed_a(i_local, k)
                scaled_a(i_local, 2) = alpha *
    packed_a(i_local, k + 1)
\end{Code}
\endgroup
\end{minipage}\par\medskip

\clearpage

\fontsize{9.9}{12.2}\selectfont
\topic{B.4 Largest Paired Ratio by Generation Configuration for GEMM}
For each configuration, we selected the largest paired ratio among 12 comparisons (three trial pairs over four rounds). To obtain the percentage gain, we subtracted 1 from the unrounded paired ratio and multiplied by 100. For aggregate R4 results, see Table~VII.\par
\begin{multicols}{2}
\subtopic{Codex, trial 1, R1 --- 1.53$\times$}
Runtime was 8.27~s without the supervisor LLM and 5.39~s with it, a 53.38\% increase in performance. Throughput and speedup were 15.47~GFLOP/s and 4.80$\times$ without the supervisor and 23.73~GFLOP/s and 7.36$\times$ with it. Without the supervisor, the R1 code updated groups of columns in an OpenMP parallel region. The supervisor initially asked PG1.1 to partition columns and interchange loops and PG1.2 to try sequential blocking. With the supervisor, the accepted code used blocks of 16 columns by 96 rows for packing and SIMD operations on four inner-product terms at a time. The PGs adjusted the proposed block size during the search. The accepted version used only SIMD parallelism. Both conditions improved the formal record in every subsequent round. The R4 paired ratio was 1.16$\times$.\par
\subtopic{Qwen 4 GPU, trial 3, R3 --- 2.20$\times$}
Runtime was 14.22~s without the supervisor LLM and 6.46~s with it, a 120.29\% increase in performance. Throughput and speedup were 9.00~GFLOP/s and 2.79$\times$ without the supervisor and 19.83~GFLOP/s and 6.15$\times$ with it. The R1 code without the supervisor used two-dimensional parallel partitioning. The supervisor asked PG1.1 to partition columns and interchange loops and PG1.2 to use a private array of four columns by eight outputs. With the supervisor, the R1 code distributed blocks of four columns by 16 elements. The R2 version stored partial sums in a work array. For R3, the supervisor proposed moving the remainder test and unrolling the inner-product loop by two. The accepted version incorporated both. Without the supervisor, the code accumulated partial sums for ten columns. In R4, we remeasured the R3 version in the trial with the supervisor. The R4 paired ratio was 2.19$\times$.\par
\subtopic{Qwen 1 GPU, trial 3, R1 --- 1.24$\times$}
Runtime was 10.54~s without the supervisor LLM and 8.53~s with it, a 23.56\% increase in performance. Throughput and speedup were 12.15~GFLOP/s and 3.77$\times$ without the supervisor and 15.01~GFLOP/s and 4.66$\times$ with it. The R1 code without the supervisor used blocks of 32 columns. The supervisor initially asked PG1.1 to interchange sequential loops and PG1.2 to partition the work into eight columns by 128 elements. The implementation with the supervisor used output blocks of 16 columns by 32 elements and processed each inner product in blocks of 256 terms. Both implementations were sequential. R2 took 8.52~s without the supervisor and 8.51~s with it. With the supervisor, R3 took 6.94~s. The R4 paired ratio was 1.17$\times$.\par
\end{multicols}
\topic{Formal Record Improvements and Code Examples}
Tables~XXV and XXVI rank candidates by their gain over the preceding formal record. Each excerpt shows the candidate in the first row. Another candidate could supersede it before the end of the round.\par
\par\noindent\begin{minipage}[t]{.487\linewidth}\raggedright\vspace{0pt}
\par\addvspace{4pt}\noindent\begin{minipage}{\linewidth}\centering\refstepcounter{table}\label{tab:25}\fontsize{8}{9.3}\selectfont TABLE \thetable\\[1pt]GEMM Without the Supervisor LLM. Top 5 of 90 Formal Record Improvements\par\vspace{2pt}
\fontsize{8}{9.7}\selectfont
\setlength{\tabcolsep}{1.1pt}\renewcommand{\arraystretch}{1.13}\begin{tabular}{>{\centering\arraybackslash}p{\dimexpr0.250\linewidth-2\tabcolsep\relax}>{\centering\arraybackslash}p{\dimexpr0.120\linewidth-2\tabcolsep\relax}>{\centering\arraybackslash}p{\dimexpr0.140\linewidth-2\tabcolsep\relax}>{\centering\arraybackslash}p{\dimexpr0.170\linewidth-2\tabcolsep\relax}>{\centering\arraybackslash}p{\dimexpr0.170\linewidth-2\tabcolsep\relax}>{\centering\arraybackslash}p{\dimexpr0.150\linewidth-2\tabcolsep\relax}}\toprule
\rowcolor{headGray}\textbf{Config.} & \textbf{Trial} & \textbf{Round} & \textbf{Before} & \textbf{After} & \textbf{Gain} \\\midrule
 Qwen 4 GPU & 1 & R1 & 39.69 & 13.81 & 2.87 \\
Codex & 2 & R1 & 39.69 & 15.28 & 2.60 \\
Qwen 1 GPU & 1 & R1 & 39.69 & 15.33 & 2.59 \\
Qwen 1 GPU & 3 & R1 & 39.69 & 15.36 & 2.58 \\
Qwen 1 GPU & 2 & R1 & 20.52 & 9.98 & 2.06 \\
\bottomrule\end{tabular}\par\end{minipage}\par\addvspace{4pt}
\par\smallskip\noindent{\fontsize{8.2}{9.8}\selectfont Before and after values are in seconds.\par}
\listingtitle{First candidate in Table~XXV}
\begingroup
\begin{Code}
do kb = 1, _PB_NK, K_BLOCK
  kend = MIN(_PB_NK, kb + K_BLOCK - 1)
  do jb = 1, _PB_NJ, J_BLOCK
    jend = MIN(_PB_NJ, jb + J_BLOCK - 1)
    do k = kb, kend
      do j = jb, jend
\end{Code}
\endgroup
\end{minipage}\hfill%
\begin{minipage}[t]{.487\linewidth}\raggedright\vspace{0pt}
\par\addvspace{4pt}\noindent\begin{minipage}{\linewidth}\centering\refstepcounter{table}\label{tab:26}\fontsize{8}{9.3}\selectfont TABLE \thetable\\[1pt]GEMM With the Supervisor LLM. Top 5 of 99 Formal Record Improvements\par\vspace{2pt}
\fontsize{8}{9.7}\selectfont
\setlength{\tabcolsep}{1.1pt}\renewcommand{\arraystretch}{1.13}\begin{tabular}{>{\centering\arraybackslash}p{\dimexpr0.250\linewidth-2\tabcolsep\relax}>{\centering\arraybackslash}p{\dimexpr0.120\linewidth-2\tabcolsep\relax}>{\centering\arraybackslash}p{\dimexpr0.140\linewidth-2\tabcolsep\relax}>{\centering\arraybackslash}p{\dimexpr0.170\linewidth-2\tabcolsep\relax}>{\centering\arraybackslash}p{\dimexpr0.170\linewidth-2\tabcolsep\relax}>{\centering\arraybackslash}p{\dimexpr0.150\linewidth-2\tabcolsep\relax}}\toprule
\rowcolor{headGray}\textbf{Config.} & \textbf{Trial} & \textbf{Round} & \textbf{Before} & \textbf{After} & \textbf{Gain} \\\midrule
 Codex & 2 & R1 & 39.69 & 7.45 & 5.33 \\
Qwen 1 GPU & 1 & R1 & 39.69 & 11.69 & 3.40 \\
Codex & 3 & R1 & 39.69 & 12.69 & 3.13 \\
Qwen 1 GPU & 3 & R1 & 39.69 & 15.24 & 2.61 \\
Qwen 4 GPU & 2 & R1 & 39.69 & 15.26 & 2.60 \\
\bottomrule\end{tabular}\par\end{minipage}\par\addvspace{4pt}
\par\smallskip\noindent{\fontsize{8.2}{9.8}\selectfont Before and after values are in seconds.\par}
\listingtitle{First candidate in Table~XXVI}
\begingroup
\begin{Code}
          do k = 1, k_limit
!$omp simd
            do lane = 1, row_count
              packed_b(lane, k) = b(row_start +
    lane - 1, k)
\end{Code}
\endgroup
\end{minipage}\par
\par\smallskip\noindent{\fontsize{8.2}{9.8}\selectfont We compared each candidate with the formal record at the time its result arrived. We used independent end-of-round measurements to compare paired trials and consecutive rounds.\par}

\clearpage

\fontsize{10}{12.4}\selectfont
\pdfbookmark[2]{Appendix B. GEMM Results of All Independent Evaluations}{app418}\par\begingroup\centering\large\bfseries Appendix~B. GEMM Results of All Independent Evaluations\par\endgroup\smallskip
 Tables~XXVII and XXVIII give 36 independent evaluations per condition. The tables list runtimes in seconds in the order measured. We used the shortest time t to calculate throughput as $128/t$ (GFLOP/s) and speedup over the baseline.\par
\medskip
\par\noindent\begin{minipage}[t]{.487\linewidth}\raggedright\vspace{0pt}
\par\addvspace{4pt}\noindent\begin{minipage}{\linewidth}\centering\refstepcounter{table}\label{tab:27}\fontsize{8}{9.3}\selectfont TABLE \thetable\\[1pt]GEMM Independent Evaluations Without the Supervisor LLM\par\vspace{2pt}
\fontsize{8}{10.1}\selectfont
\setlength{\tabcolsep}{1.1pt}\renewcommand{\arraystretch}{1.5}\begin{tabular}{>{\centering\arraybackslash}p{\dimexpr0.210\linewidth-2\tabcolsep\relax}>{\centering\arraybackslash}p{\dimexpr0.100\linewidth-2\tabcolsep\relax}>{\centering\arraybackslash}p{\dimexpr0.090\linewidth-2\tabcolsep\relax}>{\centering\arraybackslash}p{\dimexpr0.290\linewidth-2\tabcolsep\relax}>{\centering\arraybackslash}p{\dimexpr0.160\linewidth-2\tabcolsep\relax}>{\centering\arraybackslash}p{\dimexpr0.150\linewidth-2\tabcolsep\relax}}\toprule
\rowcolor{headGray}\textbf{Config.} & \textbf{Trial} & \textbf{Rd.} & \textbf{Times (s)} & \textbf{GFLOP/s} & \textbf{Speedup} \\\midrule
 Codex & 1 & R1 & 8.32, 8.27, 8.32 & 15.47 & 4.80 \\
Codex & 1 & R2 & 6.11, 6.11, 6.11 & 20.94 & 6.49 \\
Codex & 1 & R3 & 5.82, 5.83, 5.83 & 21.97 & 6.81 \\
\rowcolor{softGray}Codex & 1 & R4 & 5.80, 5.80, 5.81 & 22.05 & 6.84 \\
Codex & 2 & R1 & 6.56, 6.58, 6.58 & 19.52 & 6.05 \\
Codex & 2 & R2 & 5.70, 5.70, 5.69 & 22.50 & 6.98 \\
Codex & 2 & R3 & 5.54, 5.55, 5.56 & 23.09 & 7.16 \\
\rowcolor{softGray}Codex & 2 & R4 & 5.56, 5.54, 5.56 & 23.09 & 7.16 \\
Codex & 3 & R1 & 6.57, 6.55, 6.58 & 19.53 & 6.06 \\
Codex & 3 & R2 & 5.51, 5.51, 5.50 & 23.26 & 7.21 \\
Codex & 3 & R3 & 5.31, 5.32, 5.32 & 24.08 & 7.47 \\
\rowcolor{softGray}Codex & 3 & R4 & 5.32, 5.32, 5.31 & 24.10 & 7.47 \\
Qwen 4 GPU & 1 & R1 & 9.90, 9.89, 9.86 & 12.98 & 4.03 \\
Qwen 4 GPU & 1 & R2 & 9.06, 9.06, 9.06 & 14.13 & 4.38 \\
Qwen 4 GPU & 1 & R3 & 9.05, 9.07, 9.05 & 14.14 & 4.39 \\
\rowcolor{softGray}Qwen 4 GPU & 1 & R4 & 9.12, 9.08, 9.11 & 14.09 & 4.37 \\
Qwen 4 GPU & 2 & R1 & 9.87, 9.83, 9.86 & 13.02 & 4.04 \\
Qwen 4 GPU & 2 & R2 & 8.07, 8.08, 8.07 & 15.86 & 4.92 \\
Qwen 4 GPU & 2 & R3 & 8.08, 8.08, 8.07 & 15.85 & 4.92 \\
\rowcolor{softGray}Qwen 4 GPU & 2 & R4 & 8.05, 8.09, 8.04 & 15.91 & 4.93 \\
Qwen 4 GPU & 3 & R1 & 15.12 & 8.47 & 2.63 \\
Qwen 4 GPU & 3 & R2 & 14.49 & 8.83 & 2.74 \\
Qwen 4 GPU & 3 & R3 & 14.22 & 9.00 & 2.79 \\
\rowcolor{softGray}Qwen 4 GPU & 3 & R4 & 14.15 & 9.04 & 2.80 \\
Qwen 1 GPU & 1 & R1 & 8.87, 8.85, 8.88 & 14.46 & 4.48 \\
Qwen 1 GPU & 1 & R2 & 8.61, 8.61, 8.60 & 14.88 & 4.62 \\
Qwen 1 GPU & 1 & R3 & 7.50, 7.49, 7.49 & 17.09 & 5.30 \\
\rowcolor{softGray}Qwen 1 GPU & 1 & R4 & 7.50, 7.50, 7.50 & 17.08 & 5.30 \\
Qwen 1 GPU & 2 & R1 & 9.97, 9.99, 9.98 & 12.83 & 3.98 \\
Qwen 1 GPU & 2 & R2 & 9.98, 9.99, 9.98 & 12.82 & 3.98 \\
Qwen 1 GPU & 2 & R3 & 9.83, 9.83, 9.82 & 13.03 & 4.04 \\
\rowcolor{softGray}Qwen 1 GPU & 2 & R4 & 9.84, 9.82, 9.84 & 13.03 & 4.04 \\
Qwen 1 GPU & 3 & R1 & 10.54 & 12.15 & 3.77 \\
Qwen 1 GPU & 3 & R2 & 8.54, 8.52, 8.54 & 15.02 & 4.66 \\
Qwen 1 GPU & 3 & R3 & 8.49, 8.49, 8.49 & 15.08 & 4.68 \\
\rowcolor{softGray}Qwen 1 GPU & 3 & R4 & 8.18, 8.17, 8.17 & 15.67 & 4.86 \\
\bottomrule\end{tabular}\par\end{minipage}\par\addvspace{4pt}
\end{minipage}\hfill%
\begin{minipage}[t]{.487\linewidth}\raggedright\vspace{0pt}
\par\addvspace{4pt}\noindent\begin{minipage}{\linewidth}\centering\refstepcounter{table}\label{tab:28}\fontsize{8}{9.3}\selectfont TABLE \thetable\\[1pt]GEMM Independent Evaluations With the Supervisor LLM\par\vspace{2pt}
\fontsize{8}{10.1}\selectfont
\setlength{\tabcolsep}{1.1pt}\renewcommand{\arraystretch}{1.5}\begin{tabular}{>{\centering\arraybackslash}p{\dimexpr0.210\linewidth-2\tabcolsep\relax}>{\centering\arraybackslash}p{\dimexpr0.100\linewidth-2\tabcolsep\relax}>{\centering\arraybackslash}p{\dimexpr0.090\linewidth-2\tabcolsep\relax}>{\centering\arraybackslash}p{\dimexpr0.290\linewidth-2\tabcolsep\relax}>{\centering\arraybackslash}p{\dimexpr0.160\linewidth-2\tabcolsep\relax}>{\centering\arraybackslash}p{\dimexpr0.150\linewidth-2\tabcolsep\relax}}\toprule
\rowcolor{headGray}\textbf{Config.} & \textbf{Trial} & \textbf{Rd.} & \textbf{Times (s)} & \textbf{GFLOP/s} & \textbf{Speedup} \\\midrule
 Codex & 1 & R1 & 5.39, 5.44, 5.45 & 23.73 & 7.36 \\
Codex & 1 & R2 & 5.07, 5.07, 5.07 & 25.27 & 7.84 \\
Codex & 1 & R3 & 5.03, 5.04, 5.03 & 25.43 & 7.89 \\
\rowcolor{softGray}Codex & 1 & R4 & 5.00, 5.00, 5.00 & 25.62 & 7.95 \\
Codex & 2 & R1 & 5.70, 5.70, 5.72 & 22.44 & 6.96 \\
Codex & 2 & R2 & 5.51, 5.51, 5.51 & 23.24 & 7.21 \\
Codex & 2 & R3 & 4.99, 4.98, 4.99 & 25.68 & 7.96 \\
\rowcolor{softGray}Codex & 2 & R4 & 4.98, 5.00, 4.99 & 25.68 & 7.96 \\
Codex & 3 & R1 & 5.89, 5.92, 5.92 & 21.72 & 6.73 \\
Codex & 3 & R2 & 5.30, 5.30, 5.30 & 24.16 & 7.49 \\
Codex & 3 & R3 & 5.28, 5.28, 5.28 & 24.26 & 7.52 \\
\rowcolor{softGray}Codex & 3 & R4 & 5.23, 5.23, 5.23 & 24.49 & 7.59 \\
Qwen 4 GPU & 1 & R1 & 10.84 & 11.81 & 3.66 \\
Qwen 4 GPU & 1 & R2 & 7.71, 7.70, 7.70 & 16.62 & 5.16 \\
Qwen 4 GPU & 1 & R3 & 7.58, 7.59, 7.62 & 16.90 & 5.24 \\
\rowcolor{softGray}Qwen 4 GPU & 1 & R4 & 6.71, 6.80, 6.71 & 19.07 & 5.91 \\
Qwen 4 GPU & 2 & R1 & 8.30, 8.25, 8.31 & 15.52 & 4.81 \\
Qwen 4 GPU & 2 & R2 & 8.18, 8.30, 8.18 & 15.66 & 4.86 \\
Qwen 4 GPU & 2 & R3 & 5.71, 5.74, 5.67 & 22.56 & 7.00 \\
\rowcolor{softGray}Qwen 4 GPU & 2 & R4 & 5.42, 5.42, 5.43 & 23.63 & 7.33 \\
Qwen 4 GPU & 3 & R1 & 9.17, 9.18, 9.17 & 13.96 & 4.33 \\
Qwen 4 GPU & 3 & R2 & 7.81, 7.83, 7.83 & 16.38 & 5.08 \\
Qwen 4 GPU & 3 & R3 & 6.46, 6.47, 6.47 & 19.83 & 6.15 \\
\rowcolor{softGray}Qwen 4 GPU & 3 & R4 & 6.46, 6.48, 6.46 & 19.83 & 6.15 \\
Qwen 1 GPU & 1 & R1 & 9.45, 9.46, 9.45 & 13.55 & 4.20 \\
Qwen 1 GPU & 1 & R2 & 9.45, 9.45, 9.47 & 13.54 & 4.20 \\
Qwen 1 GPU & 1 & R3 & 6.38, 6.38, 6.38 & 20.07 & 6.22 \\
\rowcolor{softGray}Qwen 1 GPU & 1 & R4 & 6.37, 6.35, 6.34 & 20.19 & 6.26 \\
Qwen 1 GPU & 2 & R1 & 19.18 & 6.67 & 2.07 \\
Qwen 1 GPU & 2 & R2 & 15.47 & 8.27 & 2.57 \\
Qwen 1 GPU & 2 & R3 & 11.06 & 11.57 & 3.59 \\
\rowcolor{softGray}Qwen 1 GPU & 2 & R4 & 9.91, 9.87, 9.93 & 12.96 & 4.02 \\
Qwen 1 GPU & 3 & R1 & 8.53, 8.55, 8.53 & 15.01 & 4.66 \\
Qwen 1 GPU & 3 & R2 & 8.54, 8.51, 8.55 & 15.04 & 4.66 \\
Qwen 1 GPU & 3 & R3 & 7.00, 6.94, 7.00 & 18.43 & 5.72 \\
\rowcolor{softGray}Qwen 1 GPU & 3 & R4 & 6.97, 6.99, 6.97 & 18.37 & 5.70 \\
\bottomrule\end{tabular}\par\end{minipage}\par\addvspace{4pt}
\end{minipage}\par
\par\smallskip\noindent{\fontsize{8.2}{9.8}\selectfont In Tables~XXVII and XXVIII, shading marks R4 of each trial. The code was faster with the supervisor LLM in 28 of 36 comparisons overall and eight of nine pairs in R4.\par}

\clearpage

\fontsize{10}{12.3}\selectfont
\pdfbookmark[1]{Appendix C. NAS-CG Implementations and Measurements}{app426}\par\begingroup\centering\large\bfseries Appendix~C. NAS-CG Implementations and Measurements\par\endgroup\smallskip
Tables~XXIX and XXX list the five largest gains over the previous formal record in each condition. Tables~XXXI and XXXII report independent evaluations for every round. We adjusted line breaks and indentation in the excerpts to fit the columns.\par
 Table~XVIII identifies the largest gain between consecutive rounds for each condition. We compare the versions accepted in those rounds, then examine the fastest R1 versions, the largest paired ratios, individual record improvements, and the full set of independent measurements.\par
\medskip
\par\noindent\begin{minipage}[t]{.487\linewidth}\raggedright\vspace{0pt}
\topic{C.1 Without the Supervisor LLM --- Largest Gain Between Rounds}
In Qwen 4 GPU trial 2, runtime fell from 50.33~s in R3 to 10.95~s in R4, a 4.60$\times$ gain. R3 used one thread and R4 used 30 threads with close binding. In R4, the sparse matrix-vector multiplication loop assigned rows cyclically to threads, one row at a time. The thread count and work assignment changed together.\par
\listingtitle{Accepted version in R3}
\begingroup
\begin{Code}
!$omp do
         do j=1,lastrow-firstrow+1
            suml = 0.d0
            do k=rowstr(j),rowstr(j+1)-1
               suml = suml + a(k)*p(colidx(k))
            enddo
            q(j) = suml
\end{Code}
\endgroup
\listingtitle{Accepted version in R4}
\begingroup
\begin{Code}
!$omp do schedule(static,1)
         do j=1,lastrow-firstrow+1
            suml = 0.d0
            do k=rowstr(j),rowstr(j+1)-1
               suml = suml + a(k)*p(colidx(k))
            enddo
            q(j) = suml
\end{Code}
\endgroup
\end{minipage}\hfill\begin{minipage}[t]{.487\linewidth}\raggedright\vspace{0pt}
\topic{C.2 With the Supervisor LLM --- Largest Gain Between Rounds}
In Qwen 4 GPU trial 3, runtime fell from 48.55~s in R1 to 3.83~s in R2, a 12.68$\times$ gain. The thread count increased from one in R1 to 16 in R2 with spread binding. The two excerpts are identical. The full source files differed in comments and whitespace, but all executable statements and OpenMP directives matched.\par
\listingtitle{Accepted version in R1}
\begingroup
\begin{Code}
!$omp do
         do j=1,lastrow-firstrow+1
            suml = 0.d0
            do k=rowstr(j),rowstr(j+1)-1
               suml = suml + a(k)*p(colidx(k))
            enddo
            q(j) = suml
\end{Code}
\endgroup
\listingtitle{Accepted version in R2}
\begingroup
\begin{Code}
!$omp do
         do j=1,lastrow-firstrow+1
            suml = 0.d0
            do k=rowstr(j),rowstr(j+1)-1
               suml = suml + a(k)*p(colidx(k))
            enddo
            q(j) = suml
\end{Code}
\endgroup
\end{minipage}\par\medskip
\topic{C.3 Fastest Accepted Versions in the Independent R1 Evaluation}
For each condition, we selected the fastest version among the nine independent R1 evaluations. The two versions can come from different trials, so this comparison measures the best performance attained in each condition.\par
\par\noindent\begin{minipage}[t]{.487\linewidth}\raggedright\vspace{0pt}
\subtopic{Without the supervisor LLM, Codex, trial 2}
Independent evaluation took 1.28~s, a speedup over the baseline of 38.63$\times$. The code combined static row partitioning with a dot-product reduction on 96 threads with spread binding.\par
\listingtitle{Excerpt from the fastest R1 version}
\begingroup
\begin{Code}
!$omp do schedule(static) reduction(+:d)
         do j=1,lastrow-firstrow+1
            suml = 0.d0
            do k=rowstr(j),rowstr(j+1)-1
               suml = suml + a(k)*p(colidx(k))
            enddo
            q(j) = suml
\end{Code}
\endgroup
\end{minipage}\hfill\begin{minipage}[t]{.487\linewidth}\raggedright\vspace{0pt}
\subtopic{With the supervisor LLM, Codex, trial 2}
Independent evaluation took 1.61~s, a speedup over the baseline of 30.71$\times$. The code accessed the original CSR data directly using 96 threads with spread binding. Thus, the fastest R1 version came from a trial without the supervisor LLM.\par
\listingtitle{Excerpt from the fastest R1 version}
\begingroup
\begin{Code}
!$omp do
         do j=1,lastrow-firstrow+1
            suml = 0.d0
            do k=rowstr(j),rowstr(j+1)-1
               suml = suml + a(k)*p(colidx(k))
            enddo
            q(j) = suml
\end{Code}
\endgroup
\end{minipage}\par\medskip
\topic{C.4 Storage Formats and Accepted Settings}
All 72 independent evaluations used CSR. Of these, 48 used multiple threads and 24 used one thread. We therefore examined how thread count and row partitioning varied across accepted versions.\par

\clearpage

\fontsize{9.9}{12.2}\selectfont
\topic{C.5 Largest Paired Ratio by Generation Configuration for NAS-CG}
For each configuration, we selected the largest paired ratio among 12 comparisons (three trial pairs over four rounds). To obtain the percentage gain, we subtracted 1 from the unrounded paired ratio and multiplied by 100. For aggregate R4 results, see Table~VII.\par
\begin{multicols}{2}
\subtopic{Codex, trial 1, R1 --- 8.15$\times$}
Runtime was 13.20~s without the supervisor LLM and 1.62~s with it, a 714.81\% increase in performance. Without the supervisor, R1 used four threads with spread binding. The supervisor initially asked PG1.1 to access CSR directly and PG1.2 to replicate the vector per NUMA domain. In R1 with the supervisor, the thread count rose in stages from 32. The accepted code accessed the original CSR data directly using 64 threads with spread binding. In R2, the accepted code used eight threads without the supervisor and 69 with it. Both conditions retained their settings in R3 and R4. The R4 paired ratio was 5.18$\times$.\par
\subtopic{Qwen 4 GPU, trial 2, R3 --- 27.35$\times$}
Runtime was 50.33~s without the supervisor LLM and 1.84~s with it, a 2635.33\% increase in performance. Without the supervisor, the code ran on one thread from R1 through R3. The supervisor initially asked PG1.1 and PG1.2 to test close and spread binding with eight threads. With the supervisor, the accepted thread count rose from 25 in R1 to 150 in R2 with spread binding. For R3, the supervisor proposed comparing thread counts near 150. Because a parallel CSR version had already been accepted, the rules fixed the count at 150. The paired ratio peaked in R3 when we remeasured both R2 versions. In R4, the trial without the supervisor selected 30 threads with close binding, narrowing the gap to 6.02$\times$.\par
\subtopic{Qwen 1 GPU, trial 2, R2 --- 8.56$\times$}
Runtime was 18.32~s without the supervisor LLM and 2.14~s with it, a 756.07\% increase in performance. Without the supervisor, R1 used three threads with close binding. The supervisor initially asked PG1.1 to test 20 threads with close binding and PG1.2 to test the same count with spread binding. The trial with the supervisor selected spread binding. In R2, the team tested 40 threads with spread binding as proposed. That version set a new formal record. Both conditions kept their settings from R3 onward. R4 took 18.25~s without the supervisor and 2.14~s with it, a paired ratio of 8.53$\times$.\par
\end{multicols}
\topic{Formal Record Improvements and Code Examples}
Tables~XXIX and XXX rank candidates by their gain over the preceding formal record. Each excerpt shows the candidate in the first row. Another candidate could supersede it before the end of the round.\par
\par\noindent\begin{minipage}[t]{.487\linewidth}\raggedright\vspace{0pt}
\par\addvspace{4pt}\noindent\begin{minipage}{\linewidth}\centering\refstepcounter{table}\label{tab:29}\fontsize{8}{9.3}\selectfont TABLE \thetable\\[1pt]NAS-CG Without the Supervisor LLM. Top 5 of 42 Formal Record Improvements\par\vspace{2pt}
\fontsize{8}{9.7}\selectfont
\setlength{\tabcolsep}{1.1pt}\renewcommand{\arraystretch}{1.13}\begin{tabular}{>{\centering\arraybackslash}p{\dimexpr0.250\linewidth-2\tabcolsep\relax}>{\centering\arraybackslash}p{\dimexpr0.120\linewidth-2\tabcolsep\relax}>{\centering\arraybackslash}p{\dimexpr0.140\linewidth-2\tabcolsep\relax}>{\centering\arraybackslash}p{\dimexpr0.170\linewidth-2\tabcolsep\relax}>{\centering\arraybackslash}p{\dimexpr0.170\linewidth-2\tabcolsep\relax}>{\centering\arraybackslash}p{\dimexpr0.150\linewidth-2\tabcolsep\relax}}\toprule
\rowcolor{headGray}\textbf{Config.} & \textbf{Trial} & \textbf{Round} & \textbf{Before} & \textbf{After} & \textbf{Gain} \\\midrule
 Codex & 2 & R1 & 49.45 & 1.60 & 30.91 \\
Qwen 4 GPU & 1 & R1 & 13.45 & 3.85 & 3.49 \\
Qwen 4 GPU & 2 & R4 & 24.76 & 10.93 & 2.27 \\
Codex & 1 & R1 & 49.45 & 24.90 & 1.99 \\
Qwen 4 GPU & 1 & R1 & 48.01 & 24.24 & 1.98 \\
\bottomrule\end{tabular}\par\end{minipage}\par\addvspace{4pt}
\par\smallskip\noindent{\fontsize{8.2}{9.8}\selectfont Before and after values are in seconds. The first row used 96 threads.\par}
\listingtitle{First candidate in Table~XXIX}
\begingroup
\begin{Code}
!$omp do
         do j=1,lastrow-firstrow+1
            suml = 0.d0
            do k=rowstr(j),rowstr(j+1)-1
               suml = suml + a(k)*p(colidx(k))
            enddo
            q(j) = suml
\end{Code}
\endgroup
\end{minipage}\hfill%
\begin{minipage}[t]{.487\linewidth}\raggedright\vspace{0pt}
\par\addvspace{4pt}\noindent\begin{minipage}{\linewidth}\centering\refstepcounter{table}\label{tab:30}\fontsize{8}{9.3}\selectfont TABLE \thetable\\[1pt]NAS-CG With the Supervisor LLM. Top 5 of 32 Formal Record Improvements\par\vspace{2pt}
\fontsize{8}{9.7}\selectfont
\setlength{\tabcolsep}{1.1pt}\renewcommand{\arraystretch}{1.13}\begin{tabular}{>{\centering\arraybackslash}p{\dimexpr0.250\linewidth-2\tabcolsep\relax}>{\centering\arraybackslash}p{\dimexpr0.120\linewidth-2\tabcolsep\relax}>{\centering\arraybackslash}p{\dimexpr0.140\linewidth-2\tabcolsep\relax}>{\centering\arraybackslash}p{\dimexpr0.170\linewidth-2\tabcolsep\relax}>{\centering\arraybackslash}p{\dimexpr0.170\linewidth-2\tabcolsep\relax}>{\centering\arraybackslash}p{\dimexpr0.150\linewidth-2\tabcolsep\relax}}\toprule
\rowcolor{headGray}\textbf{Config.} & \textbf{Trial} & \textbf{Round} & \textbf{Before} & \textbf{After} & \textbf{Gain} \\\midrule
 Codex & 3 & R1 & 49.45 & 1.63 & 30.34 \\
Codex & 2 & R1 & 49.45 & 1.81 & 27.32 \\
Codex & 1 & R1 & 49.45 & 2.38 & 20.78 \\
Qwen 4 GPU & 1 & R1 & 49.45 & 2.90 & 17.05 \\
Qwen 4 GPU & 3 & R2 & 49.45 & 7.09 & 6.97 \\
\bottomrule\end{tabular}\par\end{minipage}\par\addvspace{4pt}
\par\smallskip\noindent{\fontsize{8.2}{9.8}\selectfont Before and after values are in seconds. The first row used 64 threads.\par}
\listingtitle{First candidate in Table~XXX}
\begingroup
\begin{Code}
!$omp do
         do j=1,lastrow-firstrow+1
            suml = 0.d0
            do k=rowstr(j),rowstr(j+1)-1
               suml = suml + a(k)*p(colidx(k))
            enddo
            q(j) = suml
\end{Code}
\endgroup
\end{minipage}\par
\par\smallskip\noindent{\fontsize{8.2}{9.8}\selectfont We compared each candidate with the formal record at the time its result arrived. We used independent end-of-round measurements to compare paired trials and consecutive rounds.\par}

\clearpage

\fontsize{10}{12.4}\selectfont
\pdfbookmark[2]{Appendix C. NAS-CG Results of All Independent Evaluations}{app483}\par\begingroup\centering\large\bfseries Appendix~C. NAS-CG Results of All Independent Evaluations\par\endgroup\smallskip
 Tables~XXXI and XXXII give 36 independent evaluations per condition. The tables list runtimes in seconds in the order measured. Speedup over the baseline uses the shortest time. In the Binding column, the number gives the thread count. S denotes spread binding and C denotes close binding.\par
\medskip
\par\noindent\begin{minipage}[t]{.487\linewidth}\raggedright\vspace{0pt}
\par\addvspace{4pt}\noindent\begin{minipage}{\linewidth}\centering\refstepcounter{table}\label{tab:31}\fontsize{8}{9.3}\selectfont TABLE \thetable\\[1pt]NAS-CG Independent Evaluations Without the Supervisor LLM\par\vspace{2pt}
\fontsize{8}{10.1}\selectfont
\setlength{\tabcolsep}{1.1pt}\renewcommand{\arraystretch}{1.5}\begin{tabular}{>{\centering\arraybackslash}p{\dimexpr0.210\linewidth-2\tabcolsep\relax}>{\centering\arraybackslash}p{\dimexpr0.100\linewidth-2\tabcolsep\relax}>{\centering\arraybackslash}p{\dimexpr0.090\linewidth-2\tabcolsep\relax}>{\centering\arraybackslash}p{\dimexpr0.290\linewidth-2\tabcolsep\relax}>{\centering\arraybackslash}p{\dimexpr0.160\linewidth-2\tabcolsep\relax}>{\centering\arraybackslash}p{\dimexpr0.150\linewidth-2\tabcolsep\relax}}\toprule
\rowcolor{headGray}\textbf{Config.} & \textbf{Trial} & \textbf{Rd.} & \textbf{Times (s)} & \textbf{Binding} & \textbf{Speedup} \\\midrule
 Codex & 1 & R1 & 13.20 & 4 S & 3.75 \\
Codex & 1 & R2 & 7.17, 7.18, 6.91 & 8 S & 7.16 \\
Codex & 1 & R3 & 7.10, 6.96, 7.11 & 8 S & 7.10 \\
\rowcolor{softGray}Codex & 1 & R4 & 7.09, 7.16, 7.14 & 8 S & 6.97 \\
Codex & 2 & R1 & 1.29, 1.29, 1.28 & 96 S & 38.63 \\
Codex & 2 & R2 & 1.20, 1.20, 1.20 & 96 S & 41.21 \\
Codex & 2 & R3 & 1.19, 1.21, 1.21 & 96 S & 41.55 \\
\rowcolor{softGray}Codex & 2 & R4 & 1.20, 1.23, 1.19 & 96 S & 41.55 \\
Codex & 3 & R1 & 2.31, 2.50, 2.46 & 32 S & 21.41 \\
Codex & 3 & R2 & 2.07, 2.29, 2.08 & 32 S & 23.89 \\
Codex & 3 & R3 & 2.27, 2.09, 2.07 & 32 S & 23.89 \\
\rowcolor{softGray}Codex & 3 & R4 & 2.15, 2.29, 2.32 & 32 S & 23.00 \\
Qwen 4 GPU & 1 & R1 & 3.84, 3.87, 4.04 & 16 S & 12.88 \\
Qwen 4 GPU & 1 & R2 & 2.56, 2.56, 2.56 & 29 S & 19.32 \\
Qwen 4 GPU & 1 & R3 & 2.55, 2.90, 2.55 & 29 S & 19.39 \\
\rowcolor{softGray}Qwen 4 GPU & 1 & R4 & 2.69, 2.57, 2.93 & 29 S & 19.24 \\
Qwen 4 GPU & 2 & R1 & 48.53 & 1 S & 1.02 \\
Qwen 4 GPU & 2 & R2 & 49.86 & 1 S & 0.99 \\
Qwen 4 GPU & 2 & R3 & 50.33 & 1 S & 0.98 \\
\rowcolor{softGray}Qwen 4 GPU & 2 & R4 & 10.95 & 30 C & 4.52 \\
Qwen 4 GPU & 3 & R1 & 49.44 & 1 C & 1.00 \\
Qwen 4 GPU & 3 & R2 & 48.88 & 1 C & 1.01 \\
Qwen 4 GPU & 3 & R3 & 50.43 & 1 C & 0.98 \\
\rowcolor{softGray}Qwen 4 GPU & 3 & R4 & 47.06 & 1 C & 1.05 \\
Qwen 1 GPU & 1 & R1 & 47.61 & 1 C & 1.04 \\
Qwen 1 GPU & 1 & R2 & 49.41 & 1 C & 1.00 \\
Qwen 1 GPU & 1 & R3 & 49.01 & 1 C & 1.01 \\
\rowcolor{softGray}Qwen 1 GPU & 1 & R4 & 49.67 & 1 C & 1.00 \\
Qwen 1 GPU & 2 & R1 & 18.26 & 3 C & 2.71 \\
Qwen 1 GPU & 2 & R2 & 18.32 & 3 C & 2.70 \\
Qwen 1 GPU & 2 & R3 & 18.11 & 3 C & 2.73 \\
\rowcolor{softGray}Qwen 1 GPU & 2 & R4 & 18.25 & 3 C & 2.71 \\
Qwen 1 GPU & 3 & R1 & 48.96 & 1 C & 1.01 \\
Qwen 1 GPU & 3 & R2 & 47.63 & 1 C & 1.04 \\
Qwen 1 GPU & 3 & R3 & 48.72 & 1 C & 1.01 \\
\rowcolor{softGray}Qwen 1 GPU & 3 & R4 & 48.73 & 1 C & 1.01 \\
\bottomrule\end{tabular}\par\end{minipage}\par\addvspace{4pt}
\end{minipage}\hfill%
\begin{minipage}[t]{.487\linewidth}\raggedright\vspace{0pt}
\par\addvspace{4pt}\noindent\begin{minipage}{\linewidth}\centering\refstepcounter{table}\label{tab:32}\fontsize{8}{9.3}\selectfont TABLE \thetable\\[1pt]NAS-CG Independent Evaluations With the Supervisor LLM\par\vspace{2pt}
\fontsize{8}{10.1}\selectfont
\setlength{\tabcolsep}{1.1pt}\renewcommand{\arraystretch}{1.5}\begin{tabular}{>{\centering\arraybackslash}p{\dimexpr0.210\linewidth-2\tabcolsep\relax}>{\centering\arraybackslash}p{\dimexpr0.100\linewidth-2\tabcolsep\relax}>{\centering\arraybackslash}p{\dimexpr0.090\linewidth-2\tabcolsep\relax}>{\centering\arraybackslash}p{\dimexpr0.290\linewidth-2\tabcolsep\relax}>{\centering\arraybackslash}p{\dimexpr0.160\linewidth-2\tabcolsep\relax}>{\centering\arraybackslash}p{\dimexpr0.150\linewidth-2\tabcolsep\relax}}\toprule
\rowcolor{headGray}\textbf{Config.} & \textbf{Trial} & \textbf{Rd.} & \textbf{Times (s)} & \textbf{Binding} & \textbf{Speedup} \\\midrule
 Codex & 1 & R1 & 1.62, 1.63, 1.62 & 64 S & 30.52 \\
Codex & 1 & R2 & 1.37, 1.38, 1.37 & 69 S & 36.09 \\
Codex & 1 & R3 & 1.36, 1.37, 1.52 & 69 S & 36.36 \\
\rowcolor{softGray}Codex & 1 & R4 & 1.37, 1.37, 1.52 & 69 S & 36.09 \\
Codex & 2 & R1 & 1.70, 1.62, 1.61 & 96 S & 30.71 \\
Codex & 2 & R2 & 1.63, 1.60, 1.63 & 96 S & 30.91 \\
Codex & 2 & R3 & 1.66, 1.70, 1.58 & 96 S & 31.30 \\
\rowcolor{softGray}Codex & 2 & R4 & 1.74, 1.61, 1.58 & 96 S & 31.30 \\
Codex & 3 & R1 & 1.66, 1.88, 1.64 & 64 S & 30.15 \\
Codex & 3 & R2 & 1.64, 1.88, 1.63 & 64 S & 30.34 \\
Codex & 3 & R3 & 1.63, 1.63, 1.63 & 64 S & 30.34 \\
\rowcolor{softGray}Codex & 3 & R4 & 1.64, 1.63, 1.66 & 64 S & 30.34 \\
Qwen 4 GPU & 1 & R1 & 2.91, 3.07, 2.90 & 24 S & 17.05 \\
Qwen 4 GPU & 1 & R2 & 1.73, 1.69, 1.73 & 125 S & 29.26 \\
Qwen 4 GPU & 1 & R3 & 1.74, 1.72, 1.89 & 125 S & 28.75 \\
\rowcolor{softGray}Qwen 4 GPU & 1 & R4 & 1.64, 1.72, 1.68 & 125 S & 30.15 \\
Qwen 4 GPU & 2 & R1 & 2.82, 2.84, 2.82 & 25 S & 17.54 \\
Qwen 4 GPU & 2 & R2 & 1.86, 1.89, 1.85 & 150 S & 26.73 \\
Qwen 4 GPU & 2 & R3 & 1.91, 1.84, 1.86 & 150 S & 26.88 \\
\rowcolor{softGray}Qwen 4 GPU & 2 & R4 & 1.88, 1.82, 1.88 & 150 S & 27.17 \\
Qwen 4 GPU & 3 & R1 & 48.55 & 1 S & 1.02 \\
Qwen 4 GPU & 3 & R2 & 3.85, 3.83, 3.84 & 16 S & 12.91 \\
Qwen 4 GPU & 3 & R3 & 3.84, 3.84, 3.82 & 16 S & 12.95 \\
\rowcolor{softGray}Qwen 4 GPU & 3 & R4 & 3.85, 3.84, 3.81 & 16 S & 12.98 \\
Qwen 1 GPU & 1 & R1 & 48.40 & 1 S & 1.02 \\
Qwen 1 GPU & 1 & R2 & 48.06 & 1 S & 1.03 \\
Qwen 1 GPU & 1 & R3 & 49.41 & 1 S & 1.00 \\
\rowcolor{softGray}Qwen 1 GPU & 1 & R4 & 48.32 & 1 S & 1.02 \\
Qwen 1 GPU & 2 & R1 & 3.25, 3.26, 3.26 & 20 S & 15.22 \\
Qwen 1 GPU & 2 & R2 & 2.14, 2.14, 2.55 & 40 S & 23.11 \\
Qwen 1 GPU & 2 & R3 & 2.14, 2.15, 2.13 & 40 S & 23.22 \\
\rowcolor{softGray}Qwen 1 GPU & 2 & R4 & 2.16, 2.14, 2.19 & 40 S & 23.11 \\
Qwen 1 GPU & 3 & R1 & 47.90 & 1 S & 1.03 \\
Qwen 1 GPU & 3 & R2 & 48.48 & 1 S & 1.02 \\
Qwen 1 GPU & 3 & R3 & 47.50 & 1 S & 1.04 \\
\rowcolor{softGray}Qwen 1 GPU & 3 & R4 & 51.11 & 1 S & 0.97 \\
\bottomrule\end{tabular}\par\end{minipage}\par\addvspace{4pt}
\end{minipage}\par
\par\smallskip\noindent{\fontsize{8.2}{9.8}\selectfont In Tables~XXXI and XXXII, shading marks R4 of each trial. The code was faster with the supervisor LLM in 28 of 36 comparisons overall and seven of nine pairs in R4.\par}
\end{document}